# Mechanics of soft electromagnetic actuators driven by Laplace forces

Wenxin Zhang[a], Zhihao Lv[a], Guoyong Mao[a]

[a]State Key Laboratory of Fluid Power and Mechatronic Systems, Key Laboratory of Soft Machines and Smart Devices of Zhejiang Province, Center for X-Mechanics, Department of Engineering Mechanics, Zhejiang University, Hangzhou 310027, China

*Corresponding author. E-mail: guoyongmao@zju.edu.cn

## Abstract

Soft electromagnetic actuators (SEMAs) with liquid metal channels embedded in elastomers are driven by the Laplace force arising from the interaction between an electric current and an applied magnetic field. Under finite deformation, changes in channel geometry alter the current density and hence the magnitude, direction, and spatial distribution of the Laplace force, so that predicting the nonlinear response of SEMAs requires a deformation-dependent description of this loading, which has only been partially addressed so far. Here, we develop a theoretical framework to derive the Laplace force density, accounting for the applied magnetic field, the electric current, and the evolving geometry of the liquid metal channel. We further establish a nonlinear finite element method that updates the Laplace force with structural deformation and is used to numerically investigate the deformation responses of four SEMAs with different geometries and loading conditions: a soft ring, a clamped–clamped straight beam, a clamped–clamped twisted beam, and a rectangular film SEMA incorporating a double-layer liquid metal coil. The numerical results show good agreement with the corresponding theoretical predictions or experimental measurements. Particularly, our method is able to predict the instability of a ring subjected to the Laplace force, which cannot be captured by a surface-traction approach. Thus, our method provides a numerical tool for the design and optimization of advanced soft electromagnetic actuators and robots.

Keywords: Laplace force, soft electromagnetic actuator, finite deformation, liquid metal, finite element method

# 1 Introduction

Soft materials and stimuli-responsive soft actuators have attracted considerable attention for applications in biomedical engineering (Chen et al., 2024; Chung et al., 2024; Dong et al., 2024; Sun et al., 2024; Zhou et al., 2021), deployable structures (Chen et al., 2019; Zareei et al., 2020), flexible electronics (Park et al., 2026; Xu et al., 2025; Zhuang et al., 2024), and soft robotics (Li et al., 2023; Lv et al., 2026). Various actuation techniques have been developed to achieve controllable shape transformations in soft materials and structures. For example, Hajiesmaili and Clarke (2019) demonstrated the transformation of initially flat dielectric elastomer sheets into surfaces with different Gaussian curvatures through spatially varying electric fields. Inspired by plant morphogenesis, Gladman et al. (2016) developed hydrogel-based structures capable of complex shape transformations through programmed anisotropic swelling. Guo et al. (2021) achieved programmable three-dimensional shape transformations in liquid crystal elastomers (LCEs) by tailoring their molecular orientations and geometries. Liu et al. (2026) developed artificial muscles based on hierarchically structured shape-memory polymers (SMPs). The actuation characteristics of these materials depend on their underlying physical mechanisms. Dielectric elastomers typically require high driving voltages, while the response rates of thermally activated SMPs and LCEs depend on heat transfer, and those of swelling-driven hydrogels are often limited by solvent diffusion. Electromagnetic actuation based on current-carrying conductors provides an alternative approach, offering rapid response, direct electrical control of actuation forces, and the potential for programmable deformation. Mao et al. (2022) developed a small-scale soft electromagnetic robot based on curved elastomeric bilayers with embedded liquid metal channels, enabling rapid locomotion through Laplace force actuation. Ni et al. (2022) demonstrated programmable shape morphing in soft elastomeric structures by utilizing electromagnetic forces generated in embedded liquid metal microfluidic networks. Li et al. (2023) introduced self-vectoring electromagnetic soft robots (SESRs) that achieve enhanced motion capabilities by actively adjusting and combining electromagnetic vectors within different actuator subdomains. More recently, Lv et al. (2026)

developed a foldable soft electromagnetic robot featuring a six-spoke elastomeric structure with embedded liquid metal channels, achieving multimodal locomotion through Laplace-force actuation. For SEMAs with embedded liquid metal channels, accurate deformation prediction requires appropriate modeling of the interaction between electromagnetic loading and structural deformation. Under finite deformation, changes in the geometry and orientation of the liquid metal channels can alter the current density and, consequently, the magnitude, direction, and spatial distribution of the Laplace force.

Several theoretical models have been developed to predict the finite deformation of hard-magnetic soft structures under applied magnetic fields. For hard-magnetic soft materials, Zhao et al. (2019) developed a nonlinear field theory to describe the coupling between finite deformation and magnetic fields, providing a theoretical basis for predicting complex shape transformations. Wang et al. (2020) further developed a nonlinear elastica theory to describe the large deflections of hard-magnetic rods under applied magnetic fields. Abbasi et al. (2023) investigated the snap-through behavior of bistable hard-magnetic elastic beams through a combination of experiments, finite element simulations, and reduced-order modeling. Li and Wang (2024) employed an energy minimization approach to predict the deformation of magnetic soft continuum robots in nonuniform magnetic fields. Unlike actuation based on the interaction between material magnetization and magnetic fields, Laplace-force actuation relies on the interaction between electric currents and magnetic fields. In this context, Queiruga and Zohdi (2016) formulated a coupled beam model for deformable conducting wires. Amor et al. (2020) investigated the snap-through behavior of a bistable elastic beam subjected to Laplace forces and subsequently extended their study to the nonlinear dynamics and snap-through regimes of electromagnetically actuated buckled beams (Amor et al., 2023).

In soft electromagnetic actuators (SEMAs) with embedded liquid metal channels, the current path deforms with the surrounding elastomer, raising the question of how to update the distributed Laplace force as the channel changes shape. Mao et al. (2020) represented the Laplace force as an equivalent surface traction applied to the channel walls through the Abaqus user subroutine UTRACLOAD, with a magnitude $p = IB\sin\theta / w$ ($\theta$, the angle between the magnetic field $B$ and the current $I$; $w$, the channel width) and the fitted magnetic field evaluated at the current position. The current was prescribed rather than solved, so the loading entered as a boundary surface traction rather than as a body force distributed within the channel. Ni et al. (2022) adopted a staggered procedure in which Abaqus first computed the current density under prescribed port voltages, a custom Python script converted it into a Laplace force density, and the force was transferred to the mechanical model over 10–20 loading steps (Bai et al., 2022). Because the electric-field solution was not updated with the deformed geometry and the transferred force was held fixed within each step, the reorientation of the current path was not captured, and the tangent operator omitted the corresponding load-stiffness contribution; their analytical models further assumed that the current-carrying segments undergo negligible rotation, which restricted the approach to moderate, tension-dominated deformations. In addition, each nonlinear simulation took about an hour, so inverse design relied on a linear superposition model and an experimentally acquired shape library. Park et al. (2025) advanced this sequential scheme by carrying the deformed configuration forward with Abaqus restart, so that the current density and Laplace force were recomputed on the updated geometry at each loading step. Taken together, these approaches treat the electromagnetic load either as an equivalent surface traction on the channel walls or as a body force updated only between loading steps; in either case, the configuration dependence of the Laplace force is not fully captured, and the corresponding load-stiffness contribution is absent from the tangent operator.

Here, we introduce a theoretical framework that directly incorporates deformation-dependent Laplace forces into nonlinear structural analysis while simplifying the computational procedure, which is desirable for predicting the deformation of SEMAs. Starting from the expression for the magnetic vector potential and the kinematics of finite deformation, we derive a continuum formulation of the Laplace force density in the reference configuration. The formulation is discretized using eight-node hexahedral elements, with the current direction determined from the deformed element geometry. The corresponding equivalent nodal forces and load stiffness matrix are derived and implemented through a user element (UEL) subroutine, enabling the loading to be updated during nonlinear structural analysis. Our method is validated through comparisons with theoretical predictions and experimental measurements for four SEMAs: a soft ring, a straight beam, a twisted beam, and a rectangular film actuator incorporating a double-layer liquid metal coil.

The paper is organized as follows. Section 2 derives the Laplace force density in the reference configuration from the magnetic vector potential. Section 3 describes the finite element discretization and implementation, including the equivalent nodal forces and the load stiffness matrix. Section 4 validates the method against theoretical predictions and experimental measurements for four SEMAs. Section 5 discusses mesh convergence, the representation of liquid metal channel corners, and the influence of the equivalent liquid metal modulus. Section 6 summarizes the main findings and limitations.

# 2 Theoretical formulation of Laplace force in finitely deforming soft structures

As schematically illustrated in Fig. 1a, an electric current flowing through a liquid metal channel interacts with an externally applied magnetic field, generating a distributed Laplace force. The applied magnetic field is assumed to be unaffected by deformation of the conductor. The self-induced magnetic field, electromagnetic induction, and deformation-induced redistribution of current relative to the prescribed reference current field are neglected. As the structure deforms, the current density is transported from the reference configuration to the current configuration, leading to a corresponding change in the distribution of the Laplace force, as illustrated in Fig. 1b.

## 2.1 Kinematics

To describe the finite deformation of soft structures driven by the Laplace force, we first introduce the kinematic description of the deformed body. Consider a continuum body in three dimensions, and assume that $\Omega_0$ and $\Omega$ represent the regions the body occupies in the reference and current configurations, respectively. For a material point in the body, we use $\mathbf{X}$ and $\mathbf{x}$ to denote its positions in the reference and current configurations, respectively. The relationship between the reference configuration and the current configuration is described by

$$\mathbf{x} = \boldsymbol{\chi}(\mathbf{X}, t), \tag{1}$$

where $\boldsymbol{\chi}$ denotes a deformation mapping, describing how a material point in the reference configuration is mapped to its current configuration. Specifically, the displacement field is represented as

$$\mathbf{u}(\mathbf{X}, t) = \mathbf{x} - \mathbf{X}. \tag{2}$$

Under finite deformation conditions, the local deformation of the material point is described by the deformation gradient tensor $\mathbf{F}$

$$\mathbf{F} = \frac{\partial \mathbf{x}}{\partial \mathbf{X}} = \mathbf{I} + \nabla_0 \mathbf{u}, \tag{3}$$

where $\mathbf{I}$ is the second-order identity tensor, and $\nabla_0$ denotes the gradient operator with respect to reference coordinates. Specifically, an infinitesimal line element $\mathrm{d}\mathbf{X}$ in the reference configuration and its corresponding line element $\mathrm{d}\mathbf{x}$ in the current configuration satisfy

$$\mathrm{d}\mathbf{x} = \mathbf{F}\mathrm{d}\mathbf{X}. \tag{4}$$

The local volume change is characterized by the Jacobian of the deformation gradient, $J = \det \mathbf{F}$, which relates the differential volume elements in the reference and current configurations through $\mathrm{d}v = J\mathrm{d}V$, where $\mathrm{d}V$ and $\mathrm{d}v$ denote the differential volume elements in the reference and current configurations, respectively.

## 2.2 Magnetic vector potential formulation

According to Gauss’s law for magnetism, the magnetic field satisfies $\nabla \cdot \mathbf{B} = 0$. Thus, the magnetic field can be expressed in terms of a magnetic vector potential $\mathbf{A}$ as $\mathbf{B} = \nabla \times \mathbf{A}$, where $\nabla$ denotes the differential operator with respect to the spatial coordinates $\mathbf{x}$ in the current configuration (Griffiths, 2017).

However, the magnetic vector potential is not unique. For any sufficiently smooth scalar field $\psi(\mathbf{x})$, a new magnetic vector potential can be defined as $\mathbf{A}' = \mathbf{A} + \nabla_{\mathbf{x}} \psi$. Since $\nabla_{\mathbf{x}} \times \nabla_{\mathbf{x}} \psi = \mathbf{0}$, the magnetic vector potentials before and after the transformation correspond to the same magnetic field. For the uniform magnetic field $\mathbf{B}^{\text{app}}$ considered in this study, a magnetic vector potential is chosen $\mathbf{A}(\mathbf{x}) = 1/2\ \mathbf{B}^{\text{app}} \times \mathbf{x}$, which satisfies

$$\nabla_{\mathbf{x}} \times \mathbf{A} = \mathbf{B}^{\text{app}}. \tag{5}$$

The magnetic vector potential **A** depends on the current spatial coordinate **x**. In the following section, it is expressed in terms of the reference coordinate **X** using the deformation mapping given in Eq. (1).

## 2.3 The magnetic interaction energy

With the magnetic vector potential introduced in Section 2.2, we introduce the magnetic interaction energy associated with a steady current density field **j** in a magnetic field **B**:

$$\mathcal{C}_{\text{L}}[\boldsymbol{\chi}] = \int_{\Omega} \mathbf{j} \cdot \mathbf{A}(\mathbf{x}) \mathrm{d}v, \tag{6}$$

where $\Omega$ represents the region occupied by the continuum body in the current configuration, and $\mathrm{d}v$ is the corresponding volume element. The Piola transformation relates the electric current density in the current configuration to its counterpart in the reference configuration as follows:

$$\mathbf{j} = \frac{1}{J} \mathbf{F}\mathbf{J}_0. \tag{7}$$

Combining this relation with the volume transformation introduced in Section 2.1, the magnetic interaction energy can be rewritten in the reference configuration as

$$\mathcal{C}_{\text{L}}[\boldsymbol{\chi}] = \int_{\Omega_0} \mathbf{A}(\mathbf{x}) \cdot (\mathbf{F}\mathbf{J}_0) \mathrm{d}V, \tag{8}$$

where $\Omega_0$ represents the region occupied by the continuum body in the reference configuration, and $\mathrm{d}V$ is the corresponding volume element. Thus, the magnetic interaction energy density per unit reference volume can be defined as

$$c_{\text{L}} = \mathbf{A}(\mathbf{x}) \cdot (\mathbf{F}\mathbf{J}_0). \tag{9}$$

## 2.4 Variational formulation of the Laplace force

To derive the Laplace force density in the reference configuration, we consider the variation of the magnetic interaction energy defined in Eq. (8) with respect to the motion of the continuum body:

$$\delta \mathcal{C}_{\mathrm{L}} = \int_{\Omega_0} \left[ (\delta \mathbf{F} \mathbf{J}_0) \cdot \mathbf{A} + (\mathbf{F} \mathbf{J}_0) \cdot \delta \mathbf{A} \right] \mathrm{d}V, \tag{10}$$

where the first term arises from the variation of the deformation gradient tensor, and the second term arises from the dependence of the magnetic vector potential on the current coordinate $\mathbf{x}$. By using the conservation condition for the reference electric current density $\mathrm{Div}_{\mathbf{X}} \mathbf{J}_0 = 0$, the above equation can be simplified to the following expression, provided that the corresponding boundary terms vanish or are treated separately:

$$\delta \mathcal{C}_{\mathrm{L}} = \int_{\Omega_0} \delta \mathbf{u} \cdot \left[ (\nabla_{\mathbf{x}} \mathbf{A})^{\mathrm{T}} - \nabla_{\mathbf{x}} \mathbf{A} \right] \mathbf{F} \mathbf{J}_0 \, \mathrm{d}V. \tag{11}$$

Using Eq. (5), the above equation can be expressed in a more concise form:

$$\delta \mathcal{C}_{\mathrm{L}} = \int_{\Omega_0} \delta \mathbf{u} \cdot \left[ (\mathbf{F} \mathbf{J}_0) \times \mathbf{B}^{\mathrm{app}} \right] \mathrm{d}V, \tag{12}$$

From this, we can obtain the Laplace force density corresponding to the unit reference volume in the reference configuration:

$$\mathbf{f}_0^{\mathrm{L}} = (\mathbf{F} \mathbf{J}_0) \times \mathbf{B}^{\mathrm{app}}. \tag{13}$$

This result indicates that the Laplace force density in the reference configuration explicitly depends on the deformation gradient $\mathbf{F}$. Therefore, even when the reference current density and the applied magnetic field remain unchanged, the Laplace force density evolves with the deformation of the structure.

Within the present formulation, the constitutive response of the material is governed by the hyperelastic Helmholtz free energy density $W_{\mathrm{el}}$. The first Piola–Kirchhoff stress tensor is given by

$$\mathbf{P} = \frac{\partial W_{\mathrm{el}}}{\partial \mathbf{F}}. \tag{14}$$

According to the principle of virtual work, the mechanical equilibrium of the continuum body under quasi-static conditions is expressed as

$$\int_{\Omega_0} \mathbf{P} : \delta\mathbf{F} \mathrm{d}V = \int_{\Omega_0} \delta\mathbf{u} \cdot [(\mathbf{F}\mathbf{J}_0) \times \mathbf{B} \mathrm{d}V + \delta W_{\text{other}}, \tag{15}$$

where $\delta W_{\text{other}}$ denotes the virtual work of other external loads. Consequently, the Laplace force is incorporated into the mechanical equilibrium equation as a configuration-dependent body force defined per unit reference volume.

# 3 Numerical implementation

## 3.1 Finite element discretization of liquid metal

We model the liquid metal as a deformable solid with a low elastic modulus, as illustrated in Fig. 2a, so that the Laplace force derived in Section 2 can be incorporated as a body force in the finite element formulation. The liquid metal region is discretized using eight-node hexahedral elements (C3D8RH) with each node possessing three translational degrees of freedom, as shown in Fig. 2b.

For an eight-node hexahedral element, its displacement field is interpolated in terms of the nodal displacements and the corresponding shape functions:

$$\mathbf{u}(\mathbf{X}) = \sum_{K=1}^{8} N^K(\mathbf{X}) \mathbf{u}^K, \tag{16}$$

where $N^K$ and $\mathbf{u}^K$ denote the shape function and displacement vector associated with the $K$-th node, respectively. Accordingly, the deformation gradient can be expressed as

$$\mathbf{F} = \mathbf{I} + \sum_{K=1}^{8} \mathbf{u}^K \otimes \nabla_0 N^K, \tag{17}$$

where $\nabla_0$ represents the gradient operator with respect to the reference configuration coordinates. To establish the isoparametric mapping, three natural coordinates $\xi, \eta, \zeta$ are introduced to describe the position of material points within the element. The position of an arbitrary material point in the reference configuration is then expressed as

$$\mathbf{X}(\xi,\eta,\zeta) = \sum_{K=1}^{8} N^{K}(\xi,\eta,\zeta)\mathbf{X}^{K}, \tag{18}$$

where $\mathbf{X}^{K}$ denotes the position vector of the *K*-th node in the reference configuration.

## 3.2 Determination of electric current density

The local natural coordinate $\zeta$ is prescribed as the current-flow direction within each element, as illustrated in Fig. 2b. For an approximately regular hexahedral element with a uniform cross-section in the reference configuration, the initial length vector along the $\zeta$-direction is defined as

$$\mathbf{L}_0^e = 2\frac{\partial \mathbf{X}}{\partial \zeta} = 2\sum_{K=1}^{8} \mathbf{X}^{K} \frac{\partial N^{K}}{\partial \zeta}. \tag{19}$$

The corresponding initial length and unit vector along the current-flow direction are given by

$$L_0^e = |\mathbf{L}_0^e|, \tag{20}$$

$$\mathbf{T}_0^e = \frac{\mathbf{L}_0^e}{L_0^e}. \tag{21}$$

For elements in which the current-flow direction is perpendicular to the initial cross-section, the end face at $\zeta = -1$ is selected as the reference cross-section. Its initial area can be expressed as

$$A_0^e = \left. \int_{-1}^{1}\int_{-1}^{1} \left\| \frac{\partial \mathbf{X}}{\partial \xi} \times \frac{\partial \mathbf{X}}{\partial \eta} \right\| \mathrm{d}\xi \mathrm{d}\eta \right|_{\zeta=-1}. \tag{22}$$

Steady-state current flow is assumed within the liquid metal, with no current leakage through its lateral surfaces. Under charge conservation, the total current passing through any complete cross-section of a channel without junctions remains constant. Furthermore, the reference electric current density is assumed to be uniformly distributed across the channel cross-section.

Let $I_{\text{total}}$ denote the total electric current flowing through the liquid metal channel, and $A_{\text{total}}$ the total cross-sectional area of the liquid channel in the reference configuration. Under the uniform current distribution assumption, the magnitude of the reference current density within each element is given by

$$J_0^e = \frac{I_{\text{total}}}{A_{\text{total}}}. \tag{23}$$

Since the local $\zeta$-direction of the element is prescribed as the current-flow direction, the reference electric current density vector can be described as

$$\mathbf{J}_0^e = \frac{I_{\text{total}}}{A_{\text{total}}} \frac{\mathbf{L}_0^e}{L_0^e} = \frac{I_{\text{total}}}{A_{\text{total}}} \mathbf{T}_0^e \tag{24}$$

A reference electric current coefficient is introduced to simplify the subsequent calculations as

$$C_J^e = \frac{I_{\text{total}}}{A_{\text{total}} L_0^e}. \tag{25}$$

Accordingly, the reference electric current density vector can be rewritten as

$$\mathbf{J}_0^e = C_J^e \mathbf{L}_0^e. \tag{26}$$

Here $A_{\text{total}}$ represents the total initial cross-sectional area of the conducting channel, whereas $L_0^e$ denotes the initial characteristic length of the corresponding element along the current-flow direction. For a prescribed input current, $C_J^e$ is determined by the reference geometry and remains unchanged with respect to deformation during the nonlinear solution process.

### 3.3 Evaluation of Laplace force density and equivalent nodal forces

As the electric current flows along the local $\zeta$-direction, the orientation and length of the electric current path evolve with the deformation of the liquid metal. Based on the isoparametric mapping, the length vector along the $\zeta$-direction in the current configuration can be represented as

$$\mathbf{L}_{\text{current}}^e = 2 \frac{\partial \mathbf{x}}{\partial \zeta} = 2 \sum_{K=1}^{8} \mathbf{x}_k \frac{\partial N_k}{\partial \zeta} = \mathbf{F} \mathbf{L}_0^e. \tag{27}$$

Using the reference electric current coefficient $C_J^e$ defined in Section 3.2 and the Piola transformation, the electric current density vector in the current configuration is given by

$$\mathbf{j}^e = \frac{1}{J} C_J^e \mathbf{L}_{\text{current}}^e, \tag{28}$$

where $J = \det \mathbf{F}$. Under a spatially uniform applied magnetic field $\mathbf{B}^{\text{app}}$, the Laplace force density in the current configuration is

$$\mathbf{f}_{\text{L}}^e = \mathbf{j}^e \times \mathbf{B}^{\text{app}}. \tag{29}$$

To maintain consistency with the reference-configuration-based finite element formulation, the Laplace force density is expressed per unit reference volume as

$$\tilde{\mathbf{f}}_{\text{L}}^e = J\mathbf{f}_{\text{L}}^e = C_J^e (\mathbf{L}_{\text{current}}^e \times \mathbf{B}^{\text{app}}). \tag{30}$$

Eq. (30) relates the reference electric current parameters to the deformation-dependent current path. For a prescribed current and applied magnetic field, the magnitude and direction of the Laplace force density are updated according to the element deformation.

As illustrated in Fig. 2b, the continuously distributed Laplace force density is converted into equivalent nodal forces using the principle of virtual work. For an eight-node hexahedral element, the equivalent Laplace force acting on node $K$ is expressed as

$$\mathbf{F}_{\text{L}K}^e = \int_{V_0^e} N^K \tilde{\mathbf{f}}_{\text{L}}^e \, \mathrm{d}V_0. \tag{31}$$

The reference volume element is transformed into the natural coordinate system to evaluate this integral numerically through

$$\mathrm{d}V_0 = \det(\mathbf{H}_0) \mathrm{d}\xi \mathrm{d}\eta \mathrm{d}\zeta, \tag{32}$$

where $\mathbf{H}_0$ is the Jacobian matrix of the isoparametric mapping in the reference configuration, defined as

$$\mathbf{H}_0 = \frac{\partial \mathbf{X}}{\partial (\xi, \eta, \zeta)}. \tag{33}$$

With the $2 \times 2 \times 2$ Gauss quadrature, the equivalent nodal force is approximated by

$$\mathbf{F}_{\mathrm{L}K}^{e} \approx \sum_{g=1}^{8} N^{K}(\boldsymbol{\xi}_g)\tilde{\mathbf{f}}_{\mathrm{L}}^{e}(\boldsymbol{\xi}_g)\det[\mathbf{H}_0(\boldsymbol{\xi}_g)]w_g, \tag{34}$$

where $\boldsymbol{\xi}_g$ and $w_g$ denote the natural coordinate and integration weight of the g-th Gauss point, respectively. The resulting equivalent nodal forces are assembled into the element residual vector as external force contributions.

## 3.4 Load stiffness matrix

Since the Laplace force density depends on the current length vector $\mathbf{L}_{\text{current}}^{e}$, which varies with the nodal displacements, the equivalent nodal forces are displacement-dependent. Therefore, a consistent linearization of these forces is required to obtain the corresponding load stiffness matrix for the nonlinear finite element solution. Based on Eq. (27), the variation of the current length vector with respect to the nodal displacements is given by

$$\delta\mathbf{L}_{\text{current}}^{e} = 2\sum_{Q=1}^{8} \delta\mathbf{u}^{Q} \frac{\partial N^{Q}}{\partial \zeta}, \tag{35}$$

where $Q$ denotes the node whose displacement is varied. For a spatially uniform applied magnetic field $\mathbf{B}^{\text{app}}$, the corresponding antisymmetric tensor is defined as

$$\mathbf{B}^{\text{app}} = \begin{bmatrix} 0 & -B_3^{\text{app}} & B_2^{\text{app}} \\ B_3^{\text{app}} & 0 & -B_1^{\text{app}} \\ -B_2^{\text{app}} & B_1^{\text{app}} & 0 \end{bmatrix}, \tag{36}$$

which satisfies $\mathbf{v} \times \mathbf{B}^{\text{app}} = -\mathbf{B}^{\text{app}}\mathbf{v}$ for any three-dimensional vector **v**. For a prescribed electric current, the reference electric current coefficient $C_J^{e}$ remains independent of the nodal displacements. Therefore, linearizing the equivalent nodal Laplace force yields

$$\frac{\partial \mathbf{F}_{\mathrm{L}K}^{e}}{\partial \mathbf{u}^{Q}} = -2C_J^{e} \int_{V_0^{e}} N^{K} \frac{\partial N^{Q}}{\partial \zeta} \mathbf{B}^{\text{app}} \mathrm{d}V_0. \tag{37}$$

The corresponding tangent stiffness contribution of the Laplace force is given by

$$\mathbf{K}_{KQ}^{e,\text{load}} = -\frac{\partial \mathbf{F}_{\mathrm{L}K}^{e}}{\partial \mathbf{u}^{Q}} = 2C_J^{e} \int_{V_0^{e}} N^{K} \frac{\partial N^{Q}}{\partial \zeta} \mathbf{B}^{\text{app}} \mathrm{d}V_0, \tag{38}$$

where $\mathbf{K}_{KQ}^{e,\mathrm{load}}$ denotes the $3\times 3$ load stiffness matrix block associated with node $K$ and $Q$. Applying the same $2\times 2\times 2$ Gauss quadrature scheme as that used to calculate the equivalent nodal forces, the load stiffness matrix can be discretized as

$$\mathbf{K}_{KQ}^{e,\mathrm{load}} \approx 2C_J^e \sum_{g=1}^{8} N^K(\boldsymbol{\xi}_g) \frac{\partial N^Q}{\partial \zeta}(\boldsymbol{\xi}_g) \mathbf{B}^{\mathrm{app}} \det[\mathbf{H}_0(\boldsymbol{\xi}_g)] w_g. \tag{39}$$

The complete element load stiffness matrix is assembled from the $3\times 3$ blocks associated with all node pairs.

In the Abaqus UEL implementation, the equivalent nodal Laplace forces contribute to the element residual vector RHS, while the corresponding load stiffness matrix contributes to the element tangent matrix AMATRX. The element residual and tangent stiffness are expressed as

$$\mathbf{R}^e = \mathbf{F}_{\mathrm{ext}}^e - \mathbf{F}_{\mathrm{int}}^e, \tag{40}$$

$$\mathbf{K}^e = \mathbf{K}_{\mathrm{int}}^e + \mathbf{K}_{\mathrm{load}}^e, \tag{41}$$

where $\mathbf{F}_{\mathrm{ext}}^e$ includes the equivalent nodal Laplace forces, and $\mathbf{K}_{\mathrm{load}}^e$ represents their contribution to the tangent stiffness. Any additional displacement-dependent external loads require corresponding tangent contributions. Consequently, both the Laplace forces and their consistent tangent contributions are incorporated into the nonlinear finite element equilibrium equations.

# 4 Validation

In this section, based on our proposed method, we examine four configurations of SEMAs and compare our results with those of theory, experiments, or simulations based on other methods. The four SEMAs have different conductive-path configurations and deformation modes: a soft ring (uniform radial expansion), a clamped–clamped soft straight beam (large-deflection bending), a clamped–clamped twisted beam (spatial torsional deformation), and a rectangular film actuator incorporating a double-layer liquid metal coil (bending). In the simulations, the Laplace force is applied using the numerical method of Section 3, and for the ring and straight-beam cases, the results are additionally compared with those from two simplified treatments, surface traction on the reference configuration (STRC) and surface traction on the current configuration (STCC). Specifically, the ring configuration admits an axisymmetric analytical solution and therefore serves to verify our method, with the radius compared as a function of the applied current; for the straight beam, analytical, simulation, and experimental results are all available, and the midpoint displacement–current curves are compared; for the twisted beam, analytical modeling is difficult, so only the torsional deformation obtained from simulation and experiment is compared; and for the rectangular film actuator, the bending angles obtained from simulation and experiment are compared.

All simulations in this section were performed in Abaqus/Standard using eight-node linear hybrid brick elements with reduced integration (C3D8RH). The material properties and geometric parameters used in the simulations were primarily determined through experimental characterization and measurements. All experimental assemblies were positioned between the poles of an electromagnet, which produced a uniform magnetic field along the negative z-direction.

## 4.1 Material

### 4.1.1 Beam SEMA

The beam SEMAs used in Sections 4.3 and 4.4 were fabricated using Ecoflex 00-10 (Smooth-On, USA) silicone rubber. Components A and B of this silicone were mixed at a weight ratio of 1:1 and subjected to vacuum centrifugal degassing before being poured into a mold containing a silver needle of uniform diameter to form the liquid metal channel. The mold was then placed in an oven at 60 °C for 1 h to cure the elastomer. After demolding, a soft beam containing a single channel was obtained. Finally, the channel was filled with liquid metal, and electrical connections were established to complete the specimen preparation.

Uniaxial tensile tests were performed to characterize the mechanical response of the Ecoflex elastomer. A two-parameter Mooney–Rivlin model was fitted to the nominal stress–stretch data, yielding $C_{10}^{\mathrm{ECO}} = 9.595 \text{ kPa}$ and $C_{01}^{\mathrm{ECO}} = 3.927 \text{ kPa}$. The fitted coefficients were used in both the theoretical model and the finite element simulations. In the simulations, a Poisson’s ratio of 0.495 was assumed.

### 4.1.2 Rectangular film SEMA

The rectangular film SEMA used in Section 4.5 consisted of three elastomeric layers. The upper and lower layers were fabricated from polydimethylsiloxane (PDMS, SYLGARD 184, Dow, USA), each with a thickness of 0.8 mm, while the middle layer consisted of a commercially available PDMS film (DC300, Hangzhou Westru Technology Co., Ltd., China) with a thickness of 0.3 mm. The PDMS base and curing agent were mixed at a weight ratio of 10:1 and subjected to vacuum centrifugal degassing before being poured into molds designed to form the empty channels. The molds were then placed in an oven at 90 °C for 2 h to cure the PDMS. After demolding, the three layers were bonded together, and the channels were filled with liquid metal to establish the electrical coil. The resulting actuator had an overall thickness of 1.9 mm, a width of 20 mm, and a height of 22 mm.

Uniaxial tensile tests were performed on the PDMS elastomer and the PDMS film (DC300). A two-parameter Mooney–Rivlin model was fitted to the nominal stress–stretch data for each material. The fitted coefficients were $C_{10}^{\text{PDMS}} = 257.450 \text{ kPa}$ and $C_{01}^{\text{PDMS}} = -105.641 \text{ kPa}$ for the PDMS elastomer, and $C_{10}^{\text{DC}} = -384.408 \text{ kPa}$ and $C_{01}^{\text{DC}} = 587.169 \text{ kPa}$ for the PDMS film, with an assumed Poisson’s ratio of 0.495 for both materials.

### 4.1.3 Liquid metal for SEMAs

The liquid metal, composed of gallium (Ga), indium (In), and tin (Sn) with a weight ratio of 68.5:21.5:10, was purchased from Huatai Co., Ltd. (China). It was modeled as an equivalent low-stiffness solid using a two-parameter Mooney–Rivlin model, with material parameters $E^{\text{LM}} = 1 \text{ kPa}$, $C_{10}^{\text{LM}} = C_{01}^{\text{LM}} = 8.361 \times 10^{-2} \text{ kPa}$ and Poisson’s ratio of 0.495.

## 4.2 Soft ring

First, we consider a soft ring with a reference centerline radius of $R_0 = 8$ mm. A magnetic field $\mathbf{B}$ is applied along the positive z-axis; with the current flowing in the azimuthal direction, this produces a radially outward Laplace force, as shown in Fig. 3a. The circular cross-section consists of a liquid metal core of radius $R_2 = 1.0$ mm surrounded by an elastomeric shell with an outer radius of $R_1 = 1.4$ mm, as illustrated in Fig. 3b. We consider axisymmetric radial expansion about the z-axis.

We analyzed this problem both theoretically and numerically, using a two-parameter Mooney–Rivlin model with $C_{10}^{\mathrm{ECO}} = 9.595 \text{ kPa}$, $C_{01}^{\mathrm{ECO}} = 3.927 \text{ kPa}$ and a Poisson’s ratio of 0.495. In the simulation, the Laplace force was applied using three methods: the proposed method in Section 3, STRC, and STCC. The radial displacements predicted by the theoretical model and obtained from the three simulations were then compared over a range of applied currents.

### 4.2.1 Theoretical model

Owing to the symmetry of this configuration, we only analyze a quarter of the ring. Uppercase symbols $(S, \Theta, Z)$ denote the reference configuration and lowercase symbols denote the current configuration. Fig. 3b depicts the relationship between these kinematic variables. The circumferential displacement vanishes on the symmetry planes $\Theta = 0$ and $\Theta = \pi/2$, and the axial displacement vanishes on the mid plane $Z = 0$. At their intersection $Q_A$ ($Z = 0$, $S = R_0 + R_1$, $\Theta = \pi/2$) and $Q_B$ ($Z = 0$, $S = R_0 + R_1$, $\Theta = 0$), $u_\Theta = u_z = 0$. For any material point $P$ in the ring, it can be described as

$$\mathbf{X} = S\mathbf{e}_r(\Theta) + Z\mathbf{e}_z, \qquad 0 \leq \Theta \leq \pi/2, \tag{42}$$

$$S = R_0 + \rho\cos\varphi, \; Z = \rho\sin\varphi, \; 0 \leq \rho \leq \mathrm{R}_1, \; 0 \leq \varphi \leq 2\pi, \tag{43}$$

where $S$ represents the distance from the material point to the axis of the ring, $Z$ represents the coordinate along the $z$-axis, $\rho$ is the distance of the material point to the center of the cross-section with the definition $\rho^2 = (S - R_0)^2 + Z^2$, and $\varphi$ is the cross-sectional polar angle describing the angular position of the material point within the cross-section of the ring. The reference cross-sectional domains occupied by the liquid metal and the elastomer are defined as

$$A_{\mathrm{LM}} = \{(S, Z) : \rho < R_2\}, \qquad A_{\mathrm{E}} = \{(S, Z) : R_2 < \rho < R_1\}. \tag{44}$$

The circumferential coordinate ranges over $0 \le \Theta \le \Delta\Theta$, where $\Delta\Theta = 2\pi$ for the full ring and $\Delta\Theta = \pi / 2$ for the quarter-ring model. The three-dimensional reference domain occupied by each phase is therefore defined as

$$\Omega_0^{\alpha} = \left\{ S\mathbf{e}_r(\Theta) + Z\mathbf{e}_z : (S, Z) \in A_{\alpha}, 0 < \Theta < \Delta\Theta \right\}, \qquad \alpha \in \{\mathrm{LM}, \mathrm{E}\}. \tag{45}$$

The corresponding reference volume element is

$$\mathrm{d}V = S\mathrm{d}S\mathrm{d}Z\mathrm{d}\Theta = S\mathrm{d}A\mathrm{d}\Theta. \tag{46}$$

Adopting the Mooney−Rivlin constitutive model for the mechanical response of this example, the nominal Helmholtz free energy density function for each material is described as follows:

$$W^{\alpha}(\mathbf{F}) = C_{10}^{\alpha}(\overline{I}_1 - 3) + C_{01}^{\alpha}(\overline{I}_2 - 3) + (J - 1)^2 / D_1^{\alpha}, \tag{47}$$

and $C_{10}^{\alpha}$, $C_{01}^{\alpha}$, $D_1^{\alpha}$ $\overline{I}_1$, $\overline{I}_2$, $J$ can be obtained from the following functions

$$C_{10}^{\alpha} + C_{01}^{\alpha} = \frac{E_0^{\alpha}}{4(1 + \nu_0^{\alpha})}, \tag{48}$$

$$D_1^{\alpha} = \frac{6(1 - 2\nu_0^{\alpha})}{E_0^{\alpha}}, \tag{49}$$

$$\mathbf{C} = \mathbf{F}^{\mathrm{T}}\mathbf{F}, \tag{50}$$

$$I_1 = \mathrm{tr}\,\mathbf{C}, \tag{51}$$

$$I_2 = \frac{1}{2}\left[ (\mathrm{tr}\,\mathbf{C})^2 - \mathrm{tr}(\mathbf{C}^2) \right], \tag{52}$$

$$\overline{I}_1 = J^{-2/3} I_1, \tag{53}$$

$$\overline{I}_2 = J^{-4/3} I_2. \tag{54}$$

Here, $E_0^{\alpha}$ and $\nu_0^{\alpha}$ denote the initial Young’s modulus and Poisson’s ratio of phase $\alpha$, respectively. The first Piola–Kirchhoff stress can be calculated as

$$\mathbf{P}^{\alpha} = 2C_{10}^{\alpha} J^{-2/3} \left( \mathbf{F} - \frac{I_1}{3} \mathbf{F}^{-\mathrm{T}} \right) + 2C_{01}^{\alpha} J^{-4/3} \left( I_1 \mathbf{F} - \mathbf{F}\mathbf{C} - \frac{2I_2}{3} \mathbf{F}^{-\mathrm{T}} \right) + \frac{2J(J-1)}{D_1^{\alpha}} \mathbf{F}^{-\mathrm{T}}. \tag{55}$$

Then, the Cauchy stress can be calculated from the first Piola–Kirchhoff stress as

$$\boldsymbol{\sigma}^{\alpha} = J^{-1} \mathbf{P}^{\alpha} \mathbf{F}^{\mathrm{T}} = 2C_{10}^{\alpha} J^{-5/3} \left( \mathbf{b} - \frac{I_1}{3} \mathbf{I} \right) + 2C_{01}^{\alpha} J^{-7/3} \left( I_1 \mathbf{b} - \mathbf{b}^2 - \frac{2I_2}{3} \mathbf{I} \right) + \frac{2(J-1)}{D_1^{\alpha}} \mathbf{I}, \tag{56}$$

where $\mathbf{b} = \mathbf{F}\mathbf{F}^{T}$.

Then we calculate the contribution of the Laplace force. We assume that the applied current flows in the azimuthal direction and the magnetic field $\mathbf{B}$ is parallel to the $z$-axis, as follows:

$$\mathbf{J}_0 = j_0 \mathbf{e}_{\theta}, \qquad j_0 = \frac{I}{A_0^{\mathrm{LM}}} = \frac{I}{\pi R_2^2}, \qquad \mathbf{B}^{\mathrm{app}} = B\mathbf{e}_{\mathrm{z}}, \tag{57}$$

where $I$ denotes the total current crossing any cross-section. The relation between the current densities is given by Eq. (7). According to Eq. (13), we can obtain the expression for the Laplace force in the reference configuration:

$$\mathbf{f}_0^{\mathrm{L}} = (\mathbf{F}\mathbf{J}_0) \times \mathbf{B}^{\mathrm{app}}. \tag{58}$$

The static equilibrium in the reference configuration is

$$\mathrm{Div}_{\mathbf{X}}\, \mathbf{P}^{\alpha} + \mathbf{f}_0^{\alpha} = \mathbf{0}, \qquad \mathbf{f}_0^{\mathrm{E}} = \mathbf{0},\ \mathbf{f}_0^{\mathrm{LM}} = \mathbf{f}_0^{\mathrm{L}}. \tag{59}$$

On the interface $\Gamma_0$ between the two phases, using the normal vectors $\mathbf{N}^{\alpha}$ that point outward from each phase respectively, there is

$$\boldsymbol{\chi}^{\mathrm{E}} = \boldsymbol{\chi}^{\mathrm{LM}}, \qquad \mathbf{P}^{\mathrm{E}} \mathbf{N}^{\mathrm{E}} + \mathbf{P}^{\mathrm{LM}} \mathbf{N}^{\mathrm{LM}} = \mathbf{0}. \tag{60}$$

The outer surface of the ring is traction-free, so $\mathbf{P}\mathbf{N} = \mathbf{0}$. For the quarter model in the first quadrant, at points $Q_A$ and $Q_B$, the displacement components $u_{\Theta}$ and $u_Z$ are zero and the tangential traction at each plane is zero. These are the mirror symmetry conditions, allowing the sections to move within their own planes.

Choose any virtual displacement field $\delta\mathbf{u}$ that satisfies the kinematic boundary conditions. Since the applied displacement remains constant during the virtual change process, the virtual displacement is zero in the constrained direction. Additionally, the complete adhesion of the two phases requires that the virtual displacement be continuous at the interface, that is, $\delta\mathbf{u}^{\mathrm{E}} = \delta\mathbf{u}^{\mathrm{LM}}$.

Multiply the static equilibrium equations of the reference configurations of each phase Eq. (59) by $\delta\mathbf{u}$, and integrate over the corresponding reference regions, resulting in

$$\int_{\Omega_0^{\alpha}} \delta\mathbf{u}\cdot \mathrm{Div}_{\mathbf{X}}\, \mathbf{P}^{\alpha}\, \mathrm{d}V + \int_{\Omega_0^{\alpha}} \delta\mathbf{u}\cdot \mathbf{f}_0^{\alpha}\, \mathrm{d}V = 0. \tag{61}$$

Integrating the stress-divergence term by parts and applying the traction and interface conditions yields the three-dimensional principle of virtual work.

$$\sum_{\alpha\in\{\mathrm{E},\mathrm{LM}\}} \int_{\Omega_0^{\alpha}} \mathbf{P}^{\alpha} : \delta\mathbf{F}\, \mathrm{d}V = \int_{\Omega_0^{\mathrm{LM}}} \delta\mathbf{u}\cdot \left[ (\mathbf{F}\mathbf{J}_0)\times \mathbf{B}^{\mathrm{app}} \right] \mathrm{d}V. \tag{62}$$

We consider the axisymmetric deformation branch without circumferential displacement. The motion is therefore written as

$$\mathbf{x} = r(S,Z)\mathbf{e}_r(\mathit{\Theta}) + z(S,Z)\mathbf{e}_z, \tag{63}$$

where $r$ and $z$ are the current coordinates, and the radial and axial displacements are $u_r = r - S,\ u_z = z - Z$, respectively. Because of the cylindrical-basis identity of $\partial\mathbf{e}_r / \partial\mathit{\Theta} = \mathbf{e}_\theta$, the reference and current elements are

$$\mathrm{d}\mathbf{X} = \mathbf{e}_r\, \mathrm{d}S + S\mathbf{e}_\theta\, \mathrm{d}\mathit{\Theta} + \mathbf{e}_z\, \mathrm{d}Z, \tag{64}$$

$$\mathrm{d}\mathbf{x} = (r_{,S}\mathbf{e}_r + z_{,S}\mathbf{e}_z)\mathrm{d}S + r\mathbf{e}_{\mathit{\Theta}}\, \mathrm{d}\mathit{\Theta} + (r_{,Z}\mathbf{e}_r + z_{,Z}\mathbf{e}_z)\mathrm{d}Z. \tag{65}$$

The deformation gradient is obtained in the current and reference local orthogonal curvilinear coordinate systems:

$$\mathbf{F} = \begin{bmatrix} r_{,S} & 0 & r_{,Z} \\ 0 & r/S & 0 \\ z_{,S} & 0 & z_{,Z} \end{bmatrix}, \qquad J = \frac{r}{S}(r_{,S} z_{,Z} - r_{,Z} z_{,S}) \,. \tag{66}$$

From Eqs. (57), (58), and (66), we obtain

$$\mathbf{F}\mathbf{J}_0 = j_0 \frac{r}{S} \mathbf{e}_\theta, \qquad \mathbf{f}_0^{\mathrm{L}} = j_0 B \frac{r}{S} \mathbf{e}_r. \tag{67}$$

For each phase, the axisymmetric strong form is

$$\begin{aligned} &\frac{\partial P_{rS}}{\partial S} + \frac{P_{rS} - P_{\theta\Theta}}{S} + \frac{\partial P_{rZ}}{\partial Z} + f_{0r} = 0, \\ &\frac{\partial P_{zS}}{\partial S} + \frac{P_{zS}}{S} + \frac{\partial P_{zZ}}{\partial Z} = 0. \end{aligned} \tag{68}$$

Substitute the volume element Eq. (46) and Eqs. (66) and (67) into Eq. (62), and cancel out the common angle $\Delta\Theta$, resulting in

$$\sum_{\alpha} \int_{A_\alpha} s[P_{rS}^{\alpha} \delta r_{,S} + P_{\theta\Theta}^{\alpha} \frac{\delta r}{S} + P_{rZ}^{\alpha} \delta r_{,Z} + P_{zS}^{\alpha} \delta z_{,S} + P_{zZ}^{\alpha} \delta z_{,Z}] \mathrm{d}A = j_0 B \int_{A_{\mathrm{LM}}} r \delta r \, \mathrm{d}A. \tag{69}$$

For the prescribed $I$, $\mathbf{B}$, and Eq. (63), the right side of Eq. (69) can be directly integrated. Define

$$\mathcal{U} = \Delta\Theta \sum_{\alpha} \int\limits_{A_\alpha} S W^{\alpha}(\mathbf{F}) \mathrm{d}A, \qquad \mathcal{M} = \frac{\Delta\Theta j_0 B}{2} \int_{A_{\mathrm{LM}}} r^2 \mathrm{d}A, \qquad \Pi = \mathcal{U} - \mathcal{M}. \tag{70}$$

Thus, $\delta\Pi = 0$ is equivalent to Eq. (69).

Starting from the magnetic vector potential $\mathbf{A} = 1/2 \mathbf{B}^{\mathrm{app}} \times \mathbf{x}$, let $\mathcal{M} = \int \mathbf{A} \cdot \mathbf{F}\mathbf{J}_0 \, \mathrm{d}V$. Under the condition that $\mathrm{Div}\, \mathbf{J}_0 = 0$, its variation also includes boundary terms $\int_{\partial\Omega_0^{\mathrm{LM}}} (\mathbf{A} \cdot \delta\mathbf{u})(\mathbf{J}_0 \cdot \mathbf{N}) \mathrm{d}\Gamma_0.$. For the cross-section of the quarter model, there is current passing through. In each radial symmetry plane, the chosen magnetic vector potential is normal to the plane, while the admissible virtual displacement lies within it. Hence, $\mathbf{A} \cdot \delta\mathbf{u} = 0$, and the boundary term vanishes. To obtain theoretical predictions for comparison with the finite element results, a three-parameter Rayleigh–Ritz approximation is adopted, with the deformation field expressed as

$$
\begin{aligned}
& r = a + b(S - R_0), \\
& z = cZ, \\
& \mathbf{q} = (a, b, c)^{\mathrm{T}},
\end{aligned}
\tag{71}
$$

where $a$ represents the deformed centerline radius, while $b$ and $c$ are the radial and axial stretch ratios; the undeformed state is $(R_0, 1, 1)$. This trial function is shared by both phases, thus ensuring the continuity of interface displacement. We require $b > 0$, $c > 0$, and $a > bR_1$ to ensure that $r > 0$ and $J > 0$ throughout the cross-section. The deformation gradient and volume ratio are

$$
\mathbf{F} = \mathrm{diag}\left( b, \frac{a + b(S - R_0)}{S}, c \right), \qquad J = bc\,\frac{a + b(S - R_0)}{S}. \tag{72}
$$

Using the geometric moments of the circular core cross-section

$$
\int_{A_{\mathrm{LM}}} (S - R_0)\mathrm{d}A = 0, \qquad \int_{A_{\mathrm{LM}}} (S - R_0)^2 \mathrm{d}A = \frac{\pi R_2^4}{4}, \tag{73}
$$

the magnetic interaction energy in Eq. (70) can be expressed as

$$
\mathcal{M}(\mathbf{q}; I) = \frac{\varDelta\varTheta IB}{2}\left( a^2 + \frac{R_2^2 b^2}{4} \right). \tag{74}
$$

Therefore, the three unknown quantities are determined by the following nonlinear algebraic equations:

$$
\begin{aligned}
& \frac{\partial \mathcal{U}}{\partial a} - \varDelta\varTheta IBa = 0, \\
& \frac{\partial \mathcal{U}}{\partial b} - \varDelta\varTheta IB\frac{R_2^2 b}{4} = 0, \\
& \frac{\partial \mathcal{U}}{\partial c} = 0.
\end{aligned}
$$

We choose the lateral point Q, which satisfies $\mathbf{X}_Q = (R_0 + R_1)e_r(\varTheta_Q), \qquad Z_Q = 0$, as the reference point for displacement comparison. The theoretical radial displacement of the lateral point *Q* is

$$
U_Q(I) = a(I) + b(I)R_1 - (R_0 + R_1). \tag{75}
$$

The stationarity equations are solved numerically by parameterizing the equilibrium branch using the deformed centerline radius $a$. The relationship between $U_Q$ and current $I$ is illustrated in Fig. 3d.

### 4.2.2 Simulation

In the simulation, the Laplace force was applied using three methods: the proposed UEL subroutine (Section 3), STRC, and STCC. The boundary conditions of the simulation were similar to those of the theoretical model. The material parameters used in the simulation are described in Section 4.1. As described in Section 3.1, the liquid metal channel was modeled as an equivalent deformable solid with a low elastic modulus so that the Laplace force could be applied as a body force in the channel.

For equivalent surface traction, the ring was modeled as a soft ring with a central cylindrical cavity, and the surface traction was added on the outer side of the inner surface of the cavity, as shown in Fig. 3c. The magnitude of the surface traction was calculated as

$$q = \frac{IB}{\pi R_2}, \tag{76}$$

and the direction of the equivalent surface traction is shown in Fig. 3c.

### 4.2.3 Results

Fig. 3d compares the radial displacement $U_Q$ of the lateral point $Q$ obtained from the theoretical solution with those predicted by three finite element simulations: the proposed method in Section 3, and two equivalent-surface-traction schemes, STRC and STCC. At small currents, the ring deformed only slightly, and the four curves nearly coincided. As $I$ increased, the ring expanded substantially, stretching the liquid metal core circumferentially; because of the Poisson effect, its cross-sectional area changed, so both the current density and the Laplace force density changed. STRC applied the equivalent traction on the reference configuration, so both its magnitude and the area on which it acted remained fixed; STCC updated the area on which the traction acted but kept its magnitude fixed. Neither method fully captured the increase in the Laplace force density, and both underestimated $U_Q$ at large currents. In contrast, the results from our method remained in close agreement with the theoretical solution and reproduced the limit point.

## 4.3 Soft straight beam with liquid metal channel

To further validate the predictive capability of our method for the deformation of SEMAs driven by the Laplace force, a soft straight beam clamped at both ends and containing a single straight liquid metal channel was considered. A uniform magnetic field was applied parallel to the z-axis, and a range of currents was passed through the channel. For several levels of pre-strain, the measured midpoint displacement–current curves were compared with theoretical and simulation predictions. Similar to Section 4.2, the simulations also used three methods to apply the Laplace force on the liquid metal channel: our method, STRC, and STCC.

### 4.3.1 Experiment

The experimental setup and geometry of the beam are shown in Figs. 4a, 4b, and 4c. Both ends of the beam were clamped using concave fixtures. A spatially uniform magnetic field of 0.5 T along the negative z-axis was applied. The longitudinal axes of the soft beam and the embedded liquid metal channel were aligned with the x-axis. When a current flowed through the liquid metal channel along its axis, the resulting Laplace force acted perpendicular to the channel axis, inducing transverse deformation of the soft beam in the x–y plane.

The deformation was recorded by a camera through a mirror inclined at 45°; the corresponding optical path is marked by the white dashed line in Fig. 4a, and the camera view is shown in Fig. 4c. In addition, a laser displacement sensor measured the midpoint displacement at mid-span; its optical path and measurement point are marked by the red dashed line in Fig. 4a and the red circle in Fig. 4c, respectively.

The beam had an effective span of $L_0$ = 30 mm, a height of $H$ = 4 mm (in the $z$-direction), and a thickness of $D$ = 1 mm (in the $y$-direction). The embedded liquid metal channel had a diameter of $\Phi$ = 0.4 mm, and its cross-sectional geometry is shown in Fig. 4b. The applied current was increased stepwise from 0 to 1.0 A at 20 levels, with a finer increment of 0.01 A over 0–0.1 A and 0.1 A over 0.1–1.0 A. The deformed configurations observed at different currents are shown in the inset of Fig. 4e.

### 4.3.2 Theoretical model

We model the soft straight beam in Fig. 4d as an extensible planar rod that undergoes finite rotations (Holzapfel, 2000). The beam bends in the x–y plane. We neglect torsion and transverse shear deformation and assume that each cross-section remains plane. Within that plane, we allow the transverse strains to vary across the thickness. We represent the liquid metal as a hyperelastic solid with low shear stiffness and use a common motion for both materials to ensure displacement continuity at their interface.

Let $S$ be the axial material coordinate in the stress-free beam, $L$ be its length, and $L_0$ be the prescribed distance between the clamps after an engineering pre-strain $\varepsilon_0$ is applied. Then we obtain

$$L = L_0 / (1 + \varepsilon_0), \qquad S \in [0, L]. \tag{77}$$

The material coordinates $Y$ and $Z$ span the thickness $D$ and width $H$, respectively. The circular channel of diameter $\Phi$ occupies the reference domain $A_{\mathrm{LM}} = \{(Y, Z) : Y^2 + Z^2 \leq (\Phi / 2)^2\}$. The elastomer occupies the remainder of the rectangular cross-section, denoted by $A_{\mathrm{E}}$.

In the current configuration, the centerline position $\mathbf{r}$, unit tangent $\boldsymbol{\tau}$, and unit normal $\mathbf{n}$ are given by

$$\mathbf{r} = x(S)\mathbf{e}_x + y(S)\mathbf{e}_y, \qquad \boldsymbol{\tau} = (\cos\theta(S), \sin\theta(S)), \qquad \mathbf{n} = (-\sin\theta(S), \cos\theta(S)). \tag{78}$$

Here $\theta$ is the angle between the tangent and the $x$-axis. A comma in a subscript denotes differentiation with respect to the coordinate that follows it. The centerline stretch $\lambda$, the material curvature k, and the spatial curvature $\kappa$ satisfy

$$\mathbf{r}_{,S} = \lambda\boldsymbol{\tau}, \qquad k = \theta_{,S}, \qquad \kappa = k / \lambda. \tag{79}$$

Let $v$ and $w$ denote the coordinates of a material point relative to the centerline along $\mathbf{n}$ and $\mathbf{e}_z$, respectively. We approximate the motion by

$$
\begin{aligned}
&\mathbf{x}(S,Y,Z) = \mathbf{r} + v\mathbf{n} + w\mathbf{e}_z, \\
&v = \lambda_Y Y + c_1 Y^2 + c_2 Z^2, \\
&w = \lambda_Z Z + c_3 YZ.
\end{aligned}
\tag{80}
$$

The two stretches $\lambda_Y$ and $\lambda_Z$ describe the thickness and width stretches at $Y = Z = 0$, and $c_1, c_2, c_3$ are coefficients with units of inverse length; all five are unknown functions of $S$. Differentiating Eq. (80) and using $\mathbf{n}_{,S} = -k\boldsymbol{\tau}$ gives the deformation gradient in the current basis $(\boldsymbol{\tau}, \mathbf{n}, \mathbf{e}_z)$ and the reference basis associated with $(S,Y,Z)$,

$$
\mathbf{F}_{\text{beam}} = \begin{bmatrix}
u & 0 & 0 \\
\lambda_{Y,S} Y + c_{1,S} Y^2 + c_{2,S} Z^2 & \lambda_Y + 2c_1 Y & 2c_2 Z \\
\lambda_{Z,S} Z + c_{3,S} YZ & c_3 Z & \lambda_Z + c_3 Y
\end{bmatrix}, \qquad u = \lambda - kv. \tag{81}
$$

We use the two-parameter Mooney–Rivlin model introduced in Section 4.2 for each material $i \in \{\text{LM}, \text{E}\}$. Let $\mathbf{d} = (\lambda_Y, \lambda_Z, c_1, c_2, c_3)$, $J = \det \mathbf{F}_{\text{beam}}$ and $\mathbf{C} = \mathbf{F}_{\text{beam}}^T \mathbf{F}_{\text{beam}}$, with $I_1 = \text{tr}\,\mathbf{C}$ and $I_2 = [I_1^2 - \text{tr}(\mathbf{C}^2)]/2$. The strain energy per unit reference length is

$$
\begin{aligned}
&\hat{\Psi}(\lambda, k, \mathbf{d}, \mathbf{d}_{,S}) = \sum_{\alpha=\text{LM},\text{E}} \int_{A^\alpha} W^\alpha(\mathbf{F}_{\text{beam}}) \mathrm{d}A, \\
&W^\alpha = C_{10}^\alpha (J^{-2/3} I_1 - 3) + C_{01}^\alpha (J^{-4/3} I_2 - 3) + (J - 1)^2 / D_1^\alpha.
\end{aligned}
\tag{82}
$$

Let $\mathbf{P}^\alpha = \partial W^\alpha / \partial \mathbf{F}_{\text{beam}}$ denote the first Piola–Kirchhoff stress in the local basis, and write $\langle g \rangle = \sum_\alpha \int_{A^\alpha} g^\alpha \, \mathrm{d}A$ as the cross-sectional integration operator. The axial force $N$ and bending moment $M$ are work-conjugate to $\lambda$ and $k$, respectively. The generalized stress resultants $G$ and $H$ are conjugate to the section fields and their axial gradients, respectively. Differentiating Eq. (82) gives

$$
\begin{aligned}
& N = \langle P_{11} \rangle, \qquad M = -\langle v P_{11} \rangle, \\
& G_Y = \langle P_{22} - kYP_{11} \rangle, \qquad H_Y = \langle YP_{21} \rangle, \\
& G_Z = \langle P_{33} \rangle, \qquad H_Z = \langle ZP_{31} \rangle, \\
& G_{c_1} = \langle 2YP_{22} - kY^2 P_{11} \rangle, \qquad H_{c_1} = \langle Y^2 P_{21} \rangle, \\
& G_{c_2} = \langle 2ZP_{23} - kZ^2 P_{11} \rangle, \qquad H_{c_2} = \langle Z^2 P_{21} \rangle, \\
& G_{c_3} = \langle ZP_{32} + YP_{33} \rangle, \qquad H_{c_3} = \langle YZP_{31} \rangle.
\end{aligned}
\tag{83}
$$

The internal virtual work of the beam is

$$
\begin{aligned}
& \delta U = \int_0^L \Big[ N\delta\lambda + M\delta k + G_Y \delta\lambda_Y + G_Z \delta\lambda_Z + H_Y \delta\lambda_{Y,S} + H_Z \delta\lambda_{Z,S} \\
& + \sum_{j=1}^{3} (G_{c_j} \delta c_j + H_{c_j} \delta c_{j,S}) \Big] \mathrm{d}S.
\end{aligned}
\tag{84}
$$

We prescribe a uniform axial current density in the reference channel and a uniform magnetic field along the negative $z$-axis. With $I$ denoting the total current crossing any cross-section, $\boldsymbol{\tau}_0 = \mathbf{e}_x$ the reference axial direction, and $B$ the field magnitude, we have

$$
\mathbf{J}_0 = j_0 \boldsymbol{\tau}_0, \qquad j_0 = \frac{I}{A_0^{\mathrm{LM}}} = \frac{I}{\pi(\varPhi/2)^2}, \qquad \mathbf{B}^{\mathrm{app}} = -B\mathbf{e}_z.
\tag{85}
$$

According to Eq. (13), we can obtain the expression for the Laplace force in the reference configuration:

$$
\mathbf{f}_0^{\mathrm{L}} = (\mathbf{F}_{\mathrm{beam}} \mathbf{J}_0) \times \mathbf{B}^{\mathrm{app}}.
\tag{86}
$$

Define the channel average $\overline{g} = (A_0^{\mathrm{LM}})^{-1} \int_{A^{\mathrm{LM}}} g \mathrm{d}A$. Substitution of Eq. (81) into Eq. (86) gives the body force and its resultant per unit reference length

$$
\begin{aligned}
& \mathbf{f}_0^{\mathrm{L}} = \frac{q_L}{A_0^{\mathrm{LM}}} (u\mathbf{n} - v_{,S} \boldsymbol{\tau}), \qquad q_{\mathrm{L}} = IB, \\
& \mathbf{p}_L = q_L [(\lambda - k\overline{v})\mathbf{n} - \overline{v}_{,S} \boldsymbol{\tau}], \qquad \overline{v} = (c_1 + c_2)\Phi^2 / 16.
\end{aligned}
\tag{87}
$$

The virtual displacement of a material point is $\delta\mathbf{x} = \delta\mathbf{r} - v\boldsymbol{\tau}\delta\theta + \mathbf{n}\delta v + \mathbf{e}_z \delta w$. Integrating $\mathbf{f}_0^{\mathrm{L}} \cdot \delta\mathbf{x}$ over the reference channel and along the beam gives

$$
\begin{aligned}
&\delta W_L = \int_0^L \left( \mathbf{p}_L \cdot \delta \mathbf{r} + \ell_L \delta\theta + f_Y \delta\lambda_Y + f_Z \delta\lambda_Z + \sum_{j=1}^{3} f_{c_j} \delta c_j \right) \mathrm{d}S, \\
&\ell_L = q_L \overline{v v_{,S}}, \qquad f_Y = q_L \overline{uY} = -q_L k \lambda_Y \Phi^2 / 16, \qquad f_Z = 0, \\
&f_{c_1} = q_L \overline{uY^2}, \qquad f_{c_2} = q_L \overline{uZ^2}, \qquad f_{c_3} = 0.
\end{aligned}
\tag{88}
$$

Here $\ell_L$ is the distributed couple about the centerline, and $f_Y, f_Z, f_{c_j}$ are the generalized loads conjugate to the section fields.

Writing the internal force as $\mathbf{R} = N\boldsymbol{\tau} + T\mathbf{n}$ (Holzapfel, 2000), where $T$ is the transverse force, we obtain the force and moment balances:

$$
\mathbf{R}_{,S} + \mathbf{p}_L = \mathbf{0}, \qquad M_{,S} + (\mathbf{r}_{,S} \times \mathbf{R}) \cdot \mathbf{e}_z + \ell_L = 0. \tag{89}
$$

After projecting onto the local basis, we obtain a complete set of equilibrium equations.

$$
\begin{aligned}
&x_{,S} = \lambda \cos\theta, \qquad y_{,S} = \lambda \sin\theta, \qquad \theta_{,S} = k, \\
&N_{,S} - kT - q_L \overline{v}_{,S} = 0, \\
&T_{,S} + kN + q_L (\lambda - k\overline{v}) = 0, \\
&M_{,S} + \lambda T + \ell_L = 0, \\
&G_Y - H_{Y,S} = f_Y, \qquad G_Z - H_{Z,S} = 0, \\
&G_{c_j} - H_{c_j,S} = f_{c_j}, \qquad j = 1, 2, 3.
\end{aligned}
\tag{90}
$$

Both ends are clamped. We impose the axial pre-strain by translating the right end face while constraining both end faces to retain their reference shape. The boundary conditions are

$$
\begin{aligned}
&x(0) = y(0) = \theta(0) = 0, \\
&x(L) = L_0, \qquad y(L) = \theta(L) = 0, \\
&\lambda_Y = \lambda_Z = 1, \qquad c_1 = c_2 = c_3 = 0 \quad (S = 0, L).
\end{aligned}
\tag{91}
$$

We discretize Eqs. (83) and (90) along the reference centerline using midpoint collocation and solve the resulting nonlinear system subject to Eq. (91) by a sparse Newton method. Fig. 4e shows the midpoint displacement predicted by the theoretical model as a function of the applied current.

#### 4.3.3 Simulation

Similar to Section 4.2, in this simulation, we also used three methods to apply the Laplace force to the soft beam: a UEL subroutine using the method proposed in Section 3, STRC, and STCC. The mesh was generated with a global mesh size of 0.1 mm. The corresponding mesh convergence analysis is presented in Section 5. To account for possible variations in pre-strain introduced during beam clamping, three initial axial pre-strains $\varepsilon_{\text{pre}}$ of 1%, 3%, and 5% were considered in the finite element simulations. The midpoint displacement $u_{\text{mid}}$ was calculated under the corresponding applied currents, and the deformed configurations obtained with the UEL subroutine are shown in the inset of Fig. 4e.

#### 4.3.4 Results

Fig. 4e compares the midpoint displacement predicted by the three simulations and the theoretical model with the experimental measurements for different applied currents and pre-strain levels. For all three pre-strain levels, the midpoint displacement increased monotonically with the applied current. At a given current, a higher pre-strain yielded a smaller displacement; at $I = 1.0$ A, increasing the pre-strain from 1% to 5% reduced $u_{\text{mid}}$ by about 28%, because the axial tension induced by pre-strain stiffened the beam against bending.

The three simulation methods and the theoretical model all reproduced the same monotonic trend. The UEL predictions were slightly higher than those of the theoretical model at high currents and agreed with the experimental data.

### 4.4 Soft twisted beam

A twisted soft beam was investigated to further evaluate the predictive capability of our method for soft structures undergoing complex spatial deformation under Laplace forces. Unlike the initially straight beam considered in Section 4.3, both the soft beam and its embedded liquid metal channel exhibited a spatially curved configuration before the application of electric current. The deformed configurations obtained experimentally under different applied currents were qualitatively compared with the corresponding numerical predictions.

### 4.4.1 Experiment

The specimen was fabricated using the same materials and procedures as in Section 4.3. The beam was initially straight, with a length of $L_{01} = 40 \text{ mm}$, and was then bent into the three-dimensional configuration shown in Fig. 5a. In this configuration, the separation between the two clamping fixtures along the x-direction was $L_{02} = 20 \text{ mm}$, and end face A was offset by 4 mm in the −z direction relative to end face B (Fig. 5b). Both ends were clamped to maintain this prescribed shape. The experimental setup and observation method were the same as those in Section 4.3, and the actuation tests were performed in a uniform magnetic field along −z.

Two current polarities were applied to evaluate the deformation under opposite Laplace force directions. For forward loading, the current was increased from 0 to 1.0 A in increments of 0.1 A; for reverse loading, the current was decreased from 0 to −0.5 A in increments of 0.1 A. Figs. 5c and 5d compare the experimentally observed and numerically predicted deformed configurations at selected forward currents (0, 0.1, 0.3, 0.5, 0.7, and 1.0 A) and reverse currents (0, −0.1, −0.2, −0.3, −0.4, and −0.5 A), respectively.

### 4.4.2 Simulation

The finite element model employed the same material parameters, constitutive model, and global mesh size of 0.1 mm as those used in the preceding straight beam. In this example, we only used a UEL subroutine using the method proposed in Section 3 to apply the Laplace force to the liquid metal channel. To reproduce the initial twisted configuration of the experimentally clamped beam, the numerical model was first subjected to a sequence of prescribed boundary displacements and then to gravitational loading. The configuration reconstruction procedure is illustrated in Fig. 5b. Initially, the beam was straight with end faces $P_1$ and $P_2$ corresponding to the orange and purple regions, respectively. Throughout the reconstruction process, end face $P_1$ remained clamped, while prescribed displacements were applied to end face $P_2$. First, end face $P_2$ was displaced in the y-direction to induce bending in the x–y plane, as shown in Stage 1. Subsequently, $P_2$ was displaced by 4 mm in the negative z-direction to introduce an out-of-plane offset, as shown in Stage 2. The end face was then moved by 20 mm in the negative x-direction, reducing the axial separation between the two ends from 40 to 20 mm, as illustrated in Stages 3 and 4. Finally, the displacement of the end face $P_2$ was constrained to maintain the reconstructed configuration, as shown in Stage 5. Following the geometric reconstruction, gravity was applied to the entire beam to establish its pre-actuation equilibrium configuration, as illustrated in Stage 6. The gravitational acceleration was set to $9.810 \text{ m/s}^2$, and the densities of Ecoflex 00-10 and the liquid metal were taken as 1070 $\text{kg/m}^3$ and 6250 $\text{kg/m}^3$, respectively. The resulting equilibrium configuration served as the initial state for the subsequent analysis with the Laplace force. The gravitational load was maintained throughout this analysis, while the applied current was increased to calculate the deformation response induced by the Laplace force.

### 4.4.3 Results

Fig. 5c compares the experimental and simulated deformed configurations. The experimental configurations are shown in gray, and the simulated ones are shown in green and superimposed on the experimental images. At zero current, the beam exhibited a twisted configuration with a local loop-like region (shown in Fig. 5a). Under forward-current loading, this region gradually opened as the current increased, and the overall configuration evolved toward an arch-like shape. The most pronounced changes occurred between 0.1 and 0.5 A, whereas increasing the current beyond 0.5 A produced relatively small changes in the overall shape. Under reverse-current loading, in contrast, the loop-like region became progressively more compact as the current magnitude increased, while the rest of the beam underwent further bending, resulting in a hook-like overall configuration. Because the beam came into contact with the fixture at reverse currents beyond −0.5 A, the comparison was restricted to the range from −0.5 to 0 A.

The simulations reproduced the distinct configurations observed for the two current polarities, including the progressive opening of the loop-like region under forward loading and its contraction under reverse loading. Despite some local differences between the experimental and simulated outlines, the overall configurations and their evolution with the current were in good qualitative agreement.

## 4.5 Rectangular film actuator incorporating a double-layer liquid metal coil

Aside from the simple wire SEMAs, a rectangular film actuator incorporating a double-layer liquid metal coil was investigated. Under a uniform magnetic field, a range of currents was applied to the actuator, and the predicted bending angles were quantitatively compared with the experimental measurements.

### 4.5.1 Experiment

The experimental setup and actuator geometry are illustrated in Fig. 6a, where the actuator was bonded to a fixture. A uniform magnetic field of 1.0 T was applied along the negative z-direction. The liquid metal coil and the electrical connections are also shown in Fig. 6a. The applied current was varied from −0.5 to 0.5 A in increments of 0.1 A, and the actuator consequently bent in the x–z plane. The deformed configurations at different currents were recorded, and the bending angle θ was determined from the acquired images.

### 4.5.2 Simulation

The finite element model was constructed using the measured geometric dimensions and material properties of each layer, with the bottom 2 mm constrained to reproduce the experimental clamping condition. In this simulation, the Laplace force was applied by our method. Because the equivalent solid representation of the liquid metal is prone to severe mesh distortion at low modulus ($E^{\mathrm{LM}} = 1\ \mathrm{kPa}$), the equivalent modulus was increased to 10 kPa to improve computational stability. In addition, sharp corners were used to represent the turns in the liquid metal channels. The effects of these modeling choices on the numerical results are examined and discussed in Section 5. The nonlinear deformation response of the actuator was simulated with the Riks method in a uniform magnetic field of 1.0 T, over the experimental current range from −0.5 to 0.5 A.

### 4.5.3 Results

Fig. 6b compares the experimentally measured and simulated bending angles as functions of the applied current. The pink markers represent the experimental measurements, while the blue curve denotes the numerical predictions. As the magnitude of the applied current increased, the absolute bending angle increased. Under positive currents, the measured bending angles were slightly larger than the corresponding numerical predictions. At 0.5 A, the experimental and simulated bending angles were 31.0° and 29.4°, respectively, whereas at −0.5 A, they were −29.7° and −29.4°, respectively. Slight asymmetry was observed in the experimental measurements. This asymmetry may have been associated with deviations from ideally symmetric boundary conditions in the experimental setup.

The experimental and simulated configurations of the SEMA at different applied currents are presented in Figs. 6c and 6d, respectively. Starting from a vertical configuration at zero current, the actuator progressively bent toward opposite directions as the current polarity was reversed, with increasing bending angles at higher current magnitudes. The simulations reproduced the principal bending configurations observed experimentally, consistent with the angular responses shown in Fig. 6b. Unlike the single-channel soft beams investigated in the preceding sections, the actuator incorporates a double-layer liquid metal coil with multiple corners. The different channel segments experience Laplace forces with different local directions. The agreement in bending angles and deformed configurations demonstrates the applicability of our method for predicting the deformation of SEMAs with complex liquid metal channels.

# 5 Discussion

## 5.1 Mesh convergence study

A global mesh size of $h_{\text{all}}$ = 0.1 mm was adopted for the two beam cases in Sections 4.3 and 4.4 to balance computational accuracy and efficiency. To assess mesh convergence, the midpoint displacement of the beam in Section 4.3 (pre-strain 1%, applied current 1.0 A) was selected as the evaluation criterion. Fig. 7 presents the results obtained with different global mesh sizes. The purple solid line represents the relative difference in the midpoint displacement with respect to the reference result obtained using a mesh size of 0.05 mm. At a mesh size of 0.1 mm, the relative difference was 0.84%. The blue dashed line in Fig. 7 further illustrates the relative difference in midpoint displacement between adjacent mesh sizes. The relative difference between the results obtained with mesh sizes of 0.1 and 0.075 mm was only 0.055%. Considering both computational accuracy and efficiency, we selected a global mesh size of 0.1 mm for the two beam cases.

## 5.2 Effect of corner geometry on Laplace force

Practical SEMAs often incorporate complex liquid metal channels with multiple corners. At a corner, the current changes direction abruptly, so the current density and the Laplace force depend on how the corner is represented geometrically. How such corners should be treated in the finite element model is therefore worth investigating.

The rectangular film SEMA in Section 4.5 is a representative example: it incorporates complex liquid metal channels with several right-angled corners. The influence of corner geometry on the calculated Laplace force was investigated to accurately predict its deformation response. We conducted four simulations with sharp-corner and rounded-corner geometries using both Abaqus and COMSOL Multiphysics. As shown in Fig. 6a, the liquid metal channels in the fabricated actuator contained sharp, right-angled corners. Therefore, the result of a sharp-corner simulation based on COMSOL Multiphysics was adopted as the reference for evaluating the other three simulations. The corner region was modeled separately, with its geometry illustrated in Fig. 8a. All parts of the corner region were clamped, and the current was prescribed to enter and exit through the two end faces, consistent with the actual current path.

Fig. 8b presents the relative differences in the resultant Laplace force predicted by the other three models with respect to the results from the sharp-corner simulation with COMSOL. The sharp-corner simulation with Abaqus differed by only 0.204%, whereas the two rounded-corner simulations deviated by 5.785% and 0.489%, respectively. Accordingly, the sharp-corner geometry was adopted in the simulations of the rectangular film SEMA.

## 5.3 Effect of the equivalent modulus of the liquid metal

In the simulation with the rectangular film SEMA, a low equivalent modulus of the liquid metal led to severe mesh distortion and convergence difficulties. Therefore, a specific SEMA (inset of Fig. 9) was established to determine an appropriate equivalent modulus of the liquid metal. The corresponding bending angle of the SEMA at a current of 0.08 A with a liquid metal modulus of 1 kPa was used as the reference for evaluating the other simulations.

As presented in Fig. 9, the blue solid line shows the relative difference in bending angle for different moduli of the liquid metal. When the equivalent modulus was increased to 10 kPa, the relative difference in bending angle remained below 1%, indicating that this increase in modulus had a limited influence on the bending response of the SEMA. Furthermore, adopting an equivalent modulus of 10 kPa effectively mitigated mesh distortion and enabled stable convergence throughout the entire current loading range in the actuator case. Therefore, considering both deformation prediction accuracy and numerical stability, we adopted an equivalent modulus of 10 kPa for the liquid metal in this work.

# 6 Conclusion

In this work, we develop a theoretical framework that derives the Laplace force density from the magnetic vector potential and the magnetic interaction energy. The related formulation is implemented through a user element subroutine with an eight-node hexahedral element in Abaqus. For a prescribed electric current and applied magnetic field, our method enables the magnitude and direction of the Laplace force to evolve with the configuration of the liquid metal channel. The method is first validated against the theoretical solution for a soft ring, whose instability is well predicted. In comparison, simulations based on surface traction cannot capture such an instability. Furthermore, our method also predicts the nonlinear response of three SEMAs, a straight beam, a twisted beam, and a rectangular film actuator, with increasingly complex liquid metal channels subjected to the Laplace force in experiments.

In summary, this work provides a practical theoretical framework and a numerical tool for predicting the nonlinear deformation of SEMAs with complex liquid metal channels. The Laplace force is applied in Abaqus through a UEL subroutine, in which the force is evaluated from the deformed element geometry. We hope our method will advance the development of SEMAs for soft robots and biomedical devices.

## CRediT authorship contribution statement

**Wenxin Zhang**: Conceptualization, Methodology, Software, Investigation, Validation, Writing – original draft, Writing – review & editing. **Zhihao Lv**: Investigation, Writing – review & editing. **Guoyong Mao**: Conceptualization, Methodology, Supervision, Funding acquisition, Writing – review & editing.

## Declaration of Interest Statement

The authors declare no competing interests.

## Acknowledgments

This work was supported by National Natural Science Foundation of China (Nos. 12372167, 12321002), 111 Project of China (No. B21034). We use generative AI and AI-assisted technologies in the writing process to improve the readability and language of the work.

## Data availability

All data needed to evaluate the conclusions in the paper are presented in the paper. Additional data related to this paper may be requested from the authors.

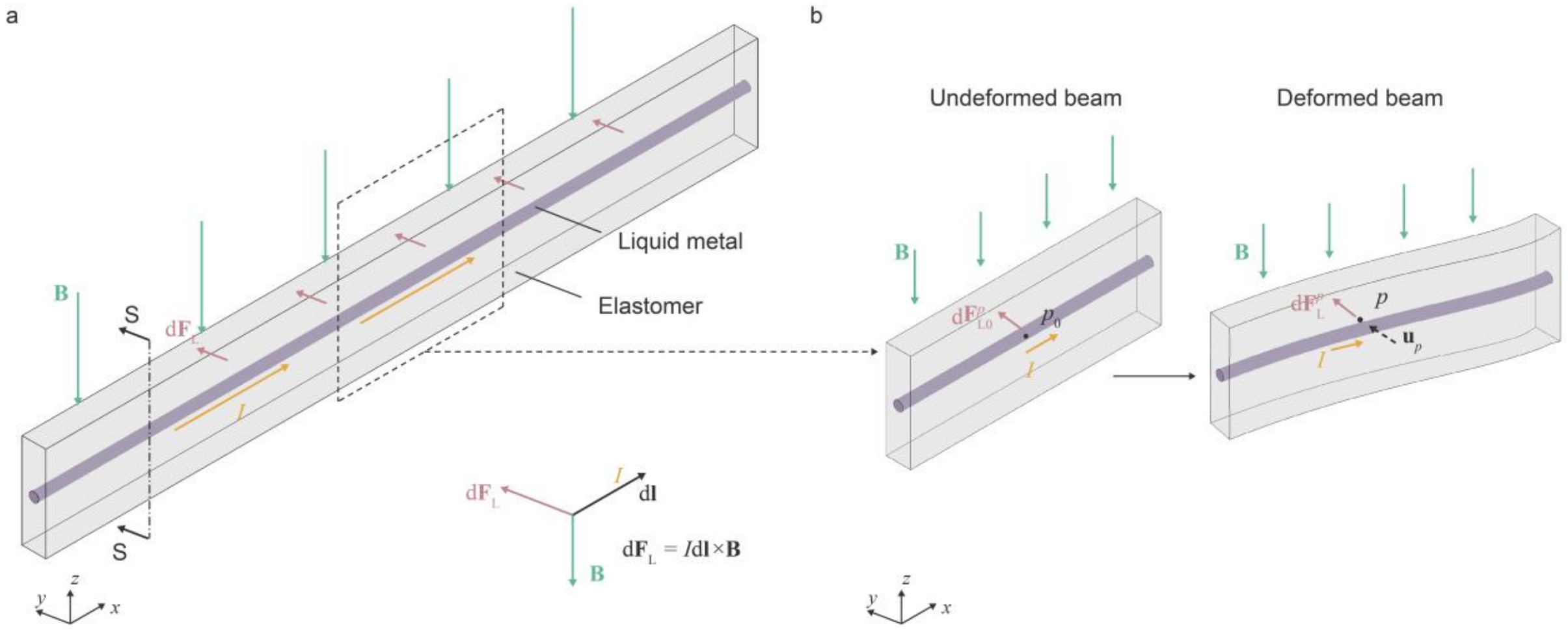

**Fig. 1. Laplace force in a soft beam with an embedded liquid metal channel.**

(a) Schematic of a soft elastomeric beam containing an embedded liquid metal channel carrying an electric current $I$ in a uniform magnetic field $\mathbf{B}$, generating a distributed Laplace force along the channel. (b) Comparison of the reference and current configurations, illustrating how structural deformation changes the local orientation of the current path and consequently the magnitude and direction of the local Laplace force.

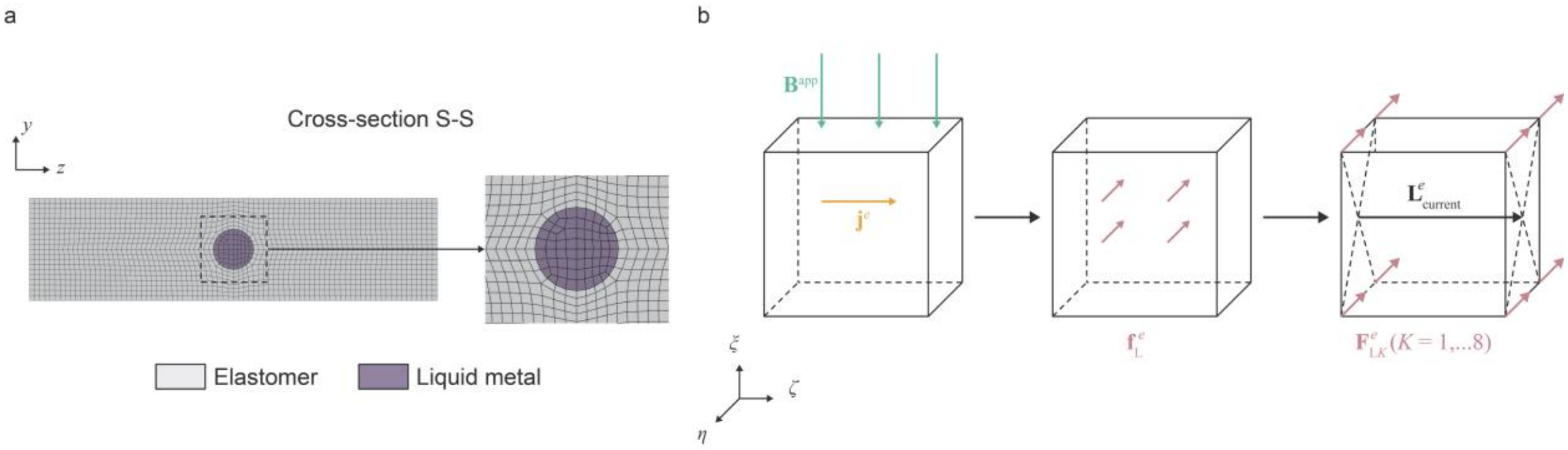

**Fig. 2. Finite-element discretization and Laplace force implementation.**

(a) Finite-element discretization of an elastomeric beam illustrated in Fig. 1 containing an embedded liquid metal channel. The liquid metal is approximated as a low-stiffness solid to track the conductive domain deformation. (b) Calculation of the Laplace force for a representative liquid metal element based on the local current direction, element current, length, and magnetic field. The resulting Laplace force density is integrated using the element shape functions to obtain the equivalent nodal forces.

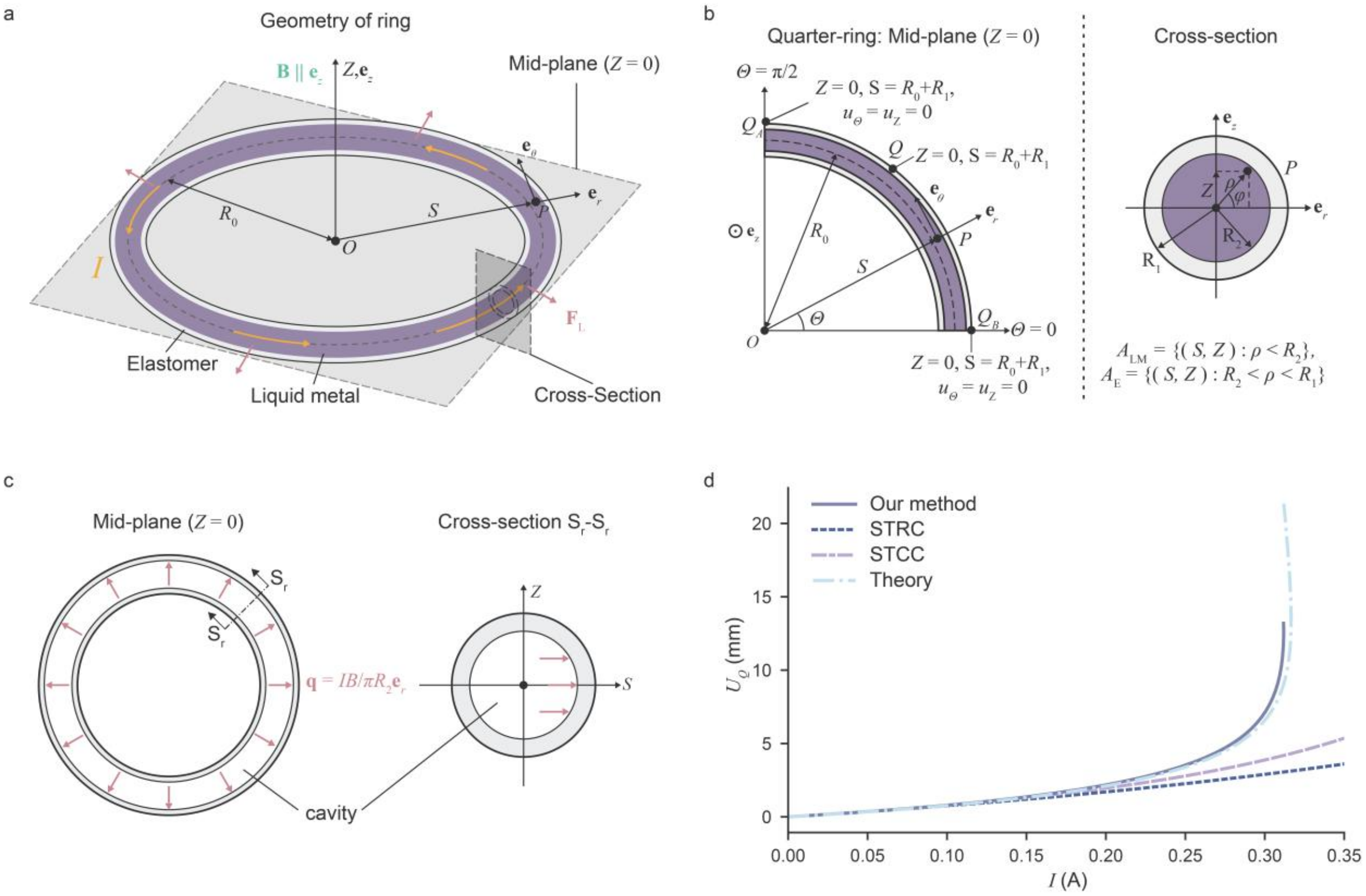

**Fig. 3. A soft ring SEMA carrying a current in a uniform magnetic field.**

(a) Geometry of the ring. A soft ring with an initial radius $R_0$, placed in a uniform magnetic field **B**. An applied current flows through the liquid metal channel of the ring, and the ring undergoes radial expansion because of the Laplace force. (b) Coordinate system and geometric parameters used in the theoretical model. Owing to the symmetry of the geometry and loading, only a quarter of the ring is considered. $S$ represents the reference radial coordinate measured from the ring axis, $Z$ represents the reference coordinate along the z-axis, and $\Theta$ represents the circumferential coordinate. The distance $\rho$ from a material point to the center of the cross-section is defined as $\rho = \sqrt{(S - R_0)^2 + Z^2}$, and $\varphi$ denotes the cross-sectional polar angle. At points QA and QB, where Z = 0 and S = R0 + R1, the displacement components $u_\Theta$ and $u_Z$ are zero. The reference cross-sectional domains occupied by the liquid metal and the elastomer are defined as $A_{\mathrm{LM}} = \{(S, Z) : \rho < R_2\}$ and $A_{\mathrm{E}} = \{(S, Z) : R_2 < \rho < R_1\}$, respectively. (c) Distribution of equivalent surface traction of the Laplace force. The surface traction is applied on the outer side of the inner surface of the cavity. (d) Comparison of the theoretical and simulation results for the radial displacement of point Q as a function of the applied current $I$ in a uniform magnetic field $B$ of 1.0 T. Solid lines represent simulation results obtained using STRC, STCC, and our method, while the dashed line represents the theoretical result.

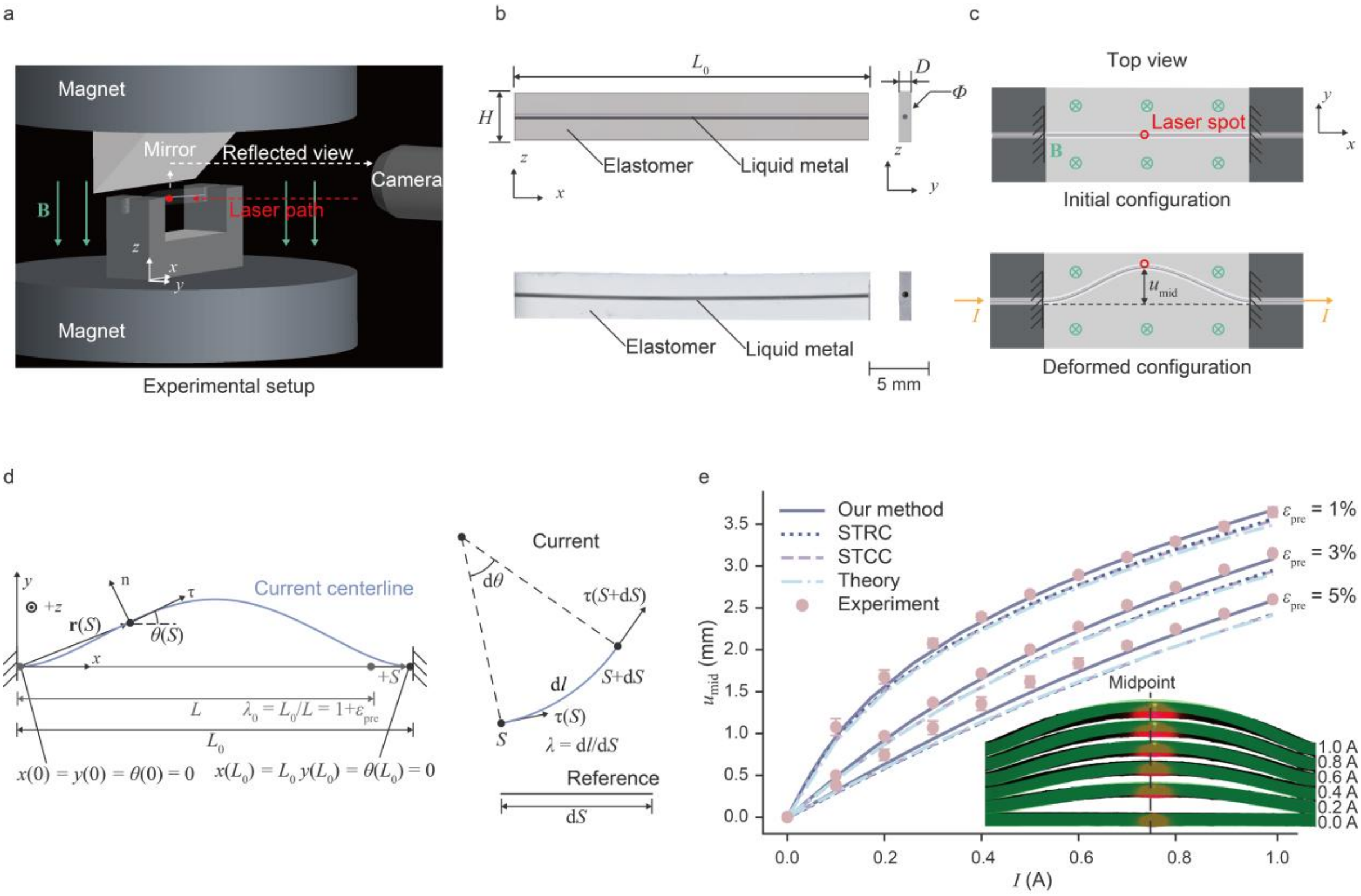

**Fig. 4. A clamped–clamped soft elastomeric beam SEMA subjected to a current load in a uniform magnetic field of 0.5 T.**

(a) Experimental setup of the clamped–clamped soft elastomeric beam SEMA. (b) Geometry of the clamped–clamped soft elastomeric beam. The beam has an effective span $L_0$ and cross-sectional dimensions H and D, with an embedded liquid metal channel of diameter $\Phi$. (c) Schematic top views. The beam is placed between the poles of an electromagnet that provides a uniform magnetic field of 0.5 T along the negative z-direction. When a current is passed along the axis of the liquid metal channel, the resulting Laplace force acts perpendicular to the axis of the channel and bends the beam. A laser displacement sensor is used to record the midpoint displacement $u_{mid}$. (d) Kinematic parameters used in the theoretical model. Different pre-strains $\varepsilon_{pre}$ are considered to account for possible variations in the experimental initial configuration. (e) Theoretical, simulation, and experimental results showing the relationship between the midpoint displacement of the clamped–clamped beam and the current in the liquid metal for pre-strains of 1%, 3%, and 5% in a uniform magnetic field of 0.5 T. Lines represent theoretical and simulation results, while symbols with error bars represent experimental results. The inset shows the superimposed experimental (black images with red laser spots) and simulated (semi-transparent green overlays) deformed configurations at different applied currents for pre-strain $\varepsilon_{\text{pre}}$ = 1%.

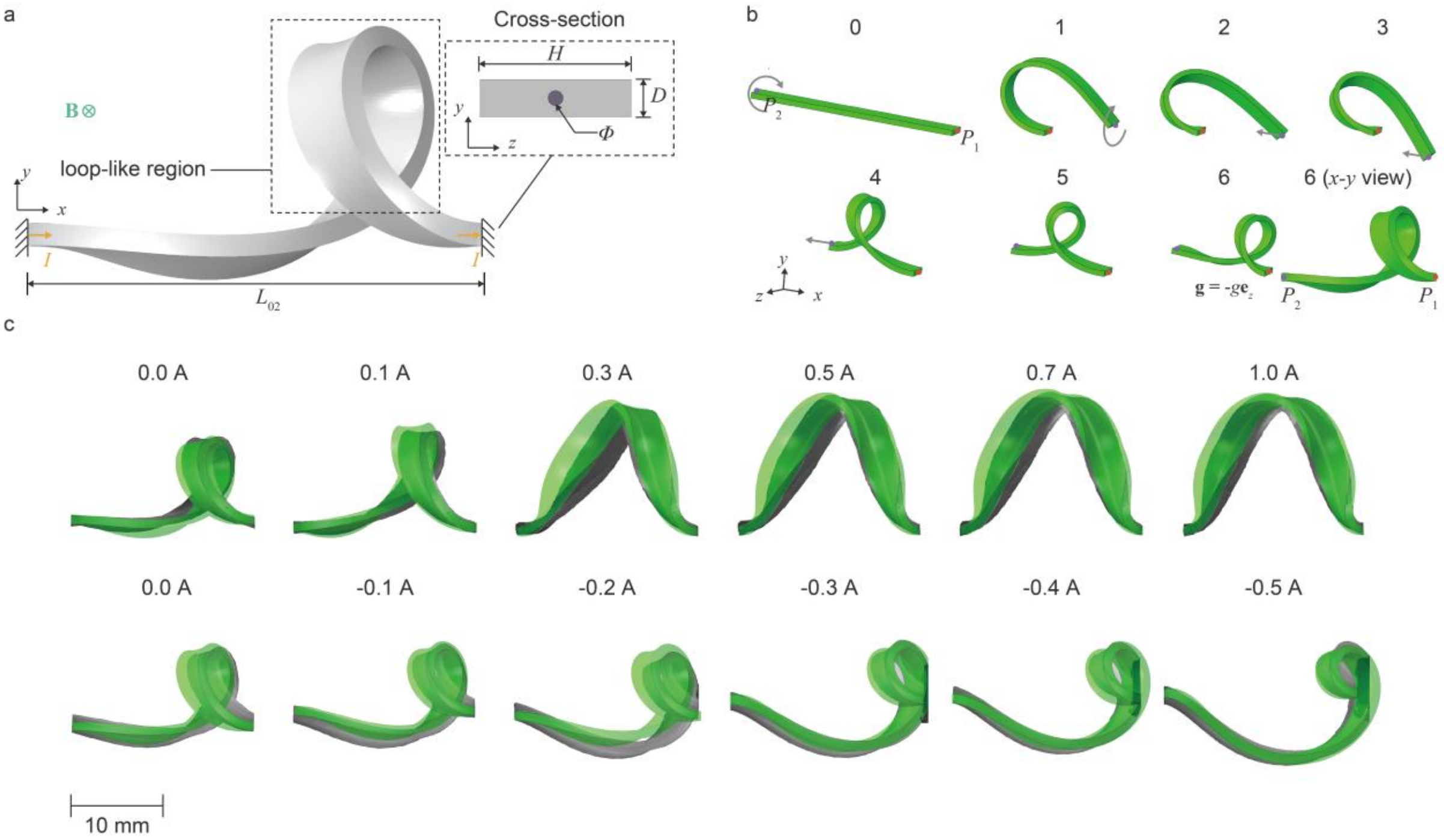

**Fig. 5. A clamped–clamped soft elastomeric beam with a twisted configuration subjected to a current load in a uniform magnetic field of 0.5 T.**

(a) Configuration and geometry of the twisted beam. The beam has an undeformed length $L_{01}$ and a clamped-end separation $L$, with cross-sectional dimensions $H$, $D$ and an embedded liquid metal channel of diameter $\Phi$. (b) Schematic illustration of the formation of the twisted configuration through sequential bending and twisting. No electric current is applied during stages 0–6. The end face at $P_1$ remains fully clamped throughout the process, while the end face at $P_2$ is displaced to form the twisted configuration and subsequently clamped. (c) Comparison of experimental and simulated deformed configurations at different applied currents in a uniform magnetic field of 0.5 T. The experimental and simulated configurations of the beam SEMAs are shown in gray and green, respectively.

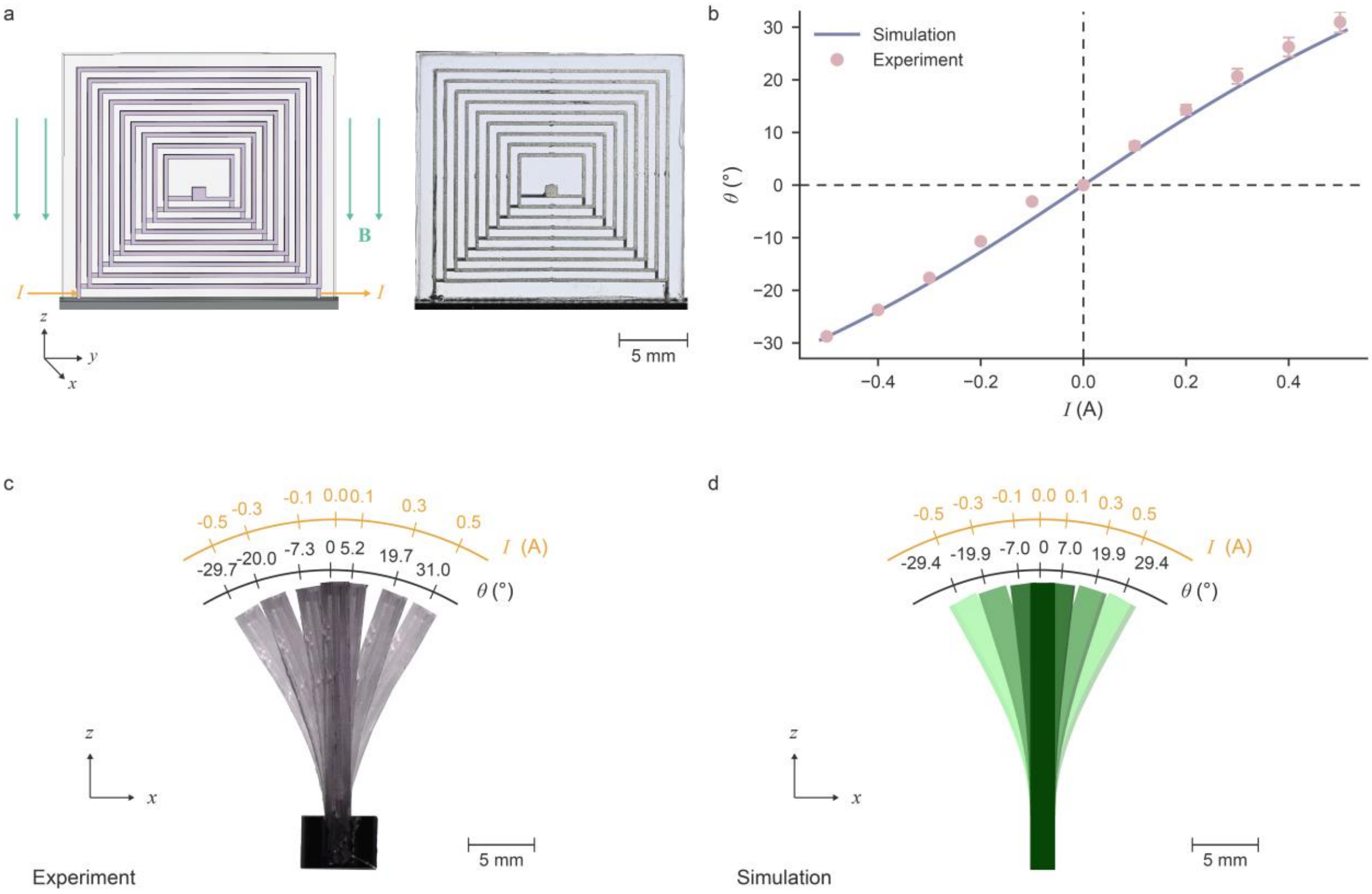

**Fig. 6. A rectangular film SEMA with a double-layer liquid metal coil subjected to a current load in a uniform magnetic field of 1.0 T.**

(a) Schematic and photograph of the actuator. The actuator contains a double layer of liquid metal channels connected in series to form a single coil. The actuator is clamped to a fixture and placed between the poles of an electromagnet. When different currents flow through the liquid metal, the resulting Laplace force causes the actuator to bend to different angles. (b) Simulation and experimental results showing the relationship between the bending angle $\theta$ of the actuator and the current $I$ in the liquid metal in a uniform magnetic field of 1.0 T. The solid line represents simulation results, while symbols with error bars represent experimental results. (c) Experimental deformed configurations of the actuator under different applied currents, with the corresponding bending angles indicated. (d) Corresponding simulated deformed configurations under the same applied currents, with the bending angles indicated.

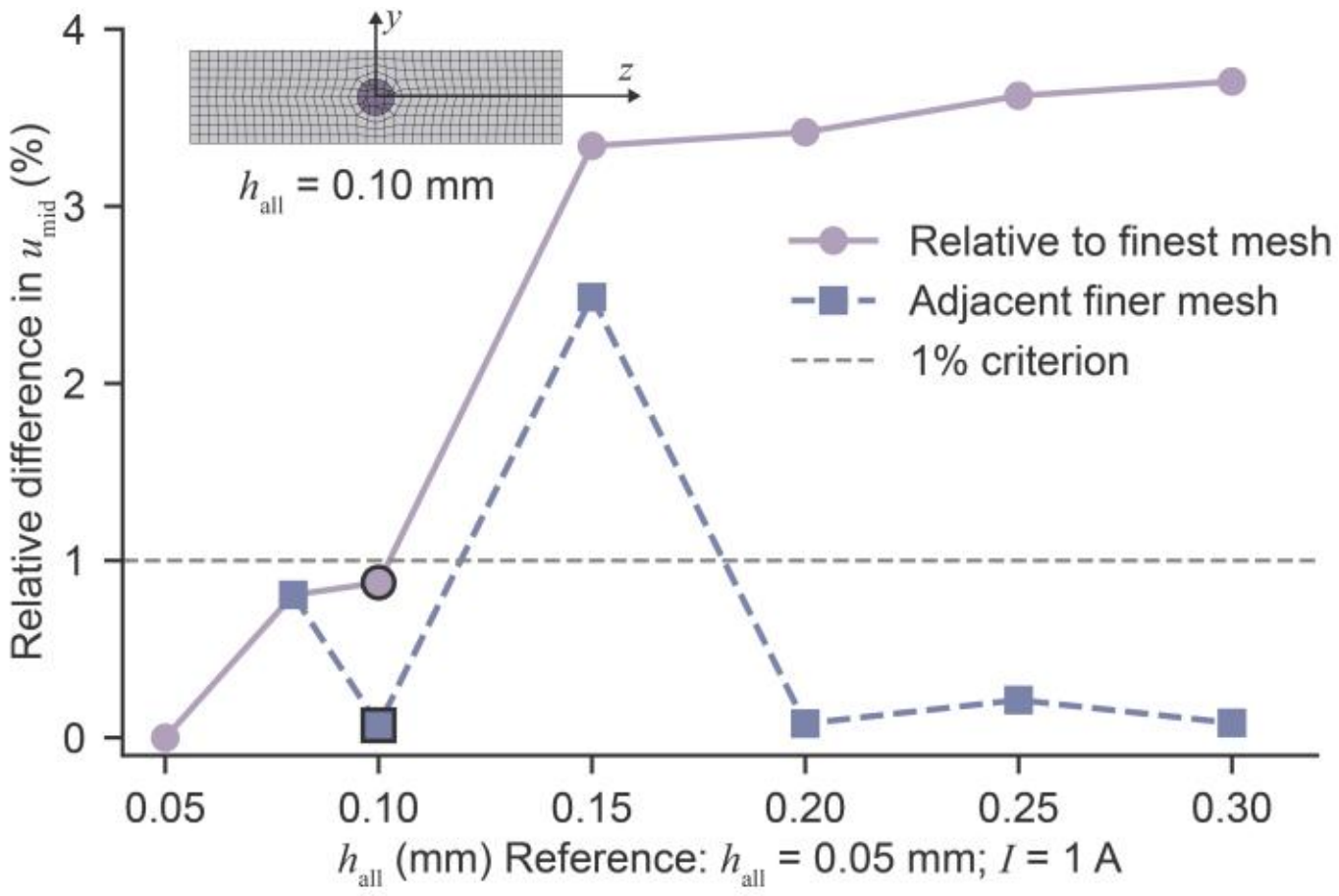

**Fig. 7. Mesh convergence tests of the midpoint displacement $u_{mid}$ of a clamped–clamped soft elastomeric beam subjected to a current of $I$ = 1 A in a uniform magnetic field of 0.5 T.**

The solid purple curve shows the relative difference from the finest mesh ($h_{all}$ = 0.05 mm), and the dashed blue curve shows the relative difference from the adjacent finer mesh, normalized by the displacement obtained with that finer mesh. The horizontal dashed line indicates the 1% criterion. Black-outlined markers denote the selected mesh size $h_{all}$ = 0.10 mm, for which the two deviations are 0.84% and 0.055%, respectively. The inset shows the corresponding cross-sectional mesh in the $x$–$y$ plane.

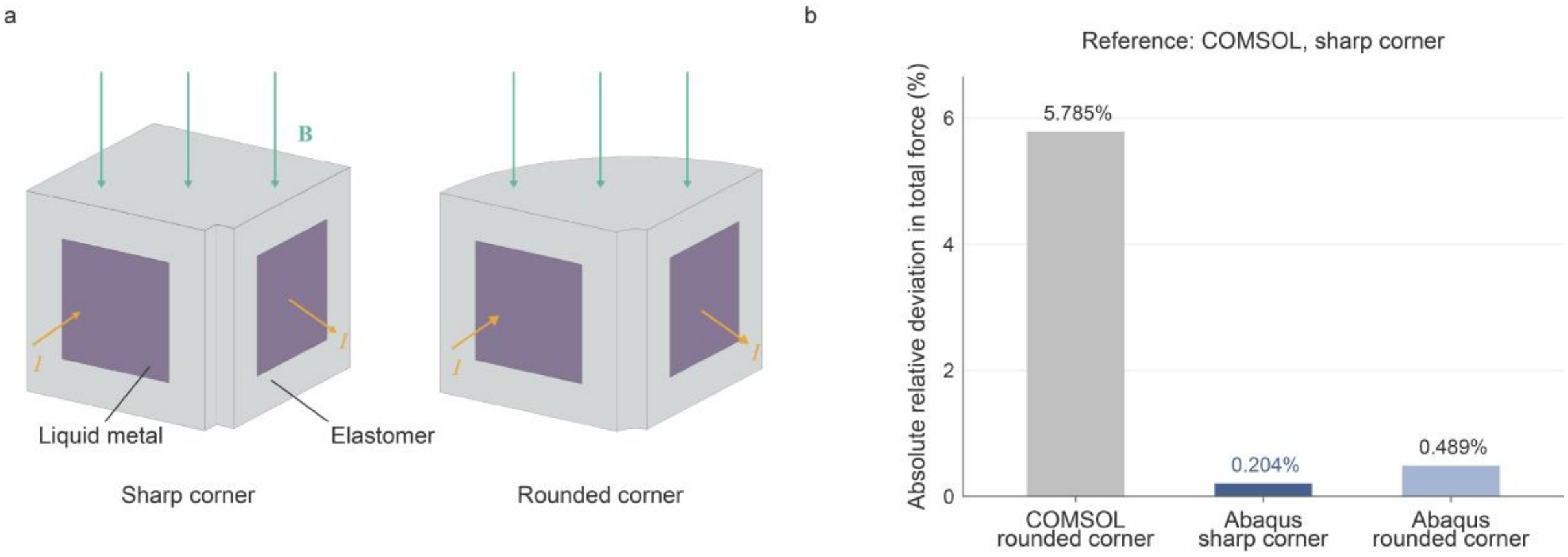

**Fig. 8. Comparison of the resultant Laplace force calculated using COMSOL and Abaqus for sharp-corner and rounded-corner geometries.**

(a) Geometries and loading conditions of the sharp-corner and rounded-corner models. The current enters the liquid metal domain through the left face and exits through the right face. Both models are in a uniform magnetic field B, and all faces are clamped. (b) Absolute relative difference in the resultant Laplace force for the three cases, using the result of the sharp-corner simulation with COMSOL as the reference.

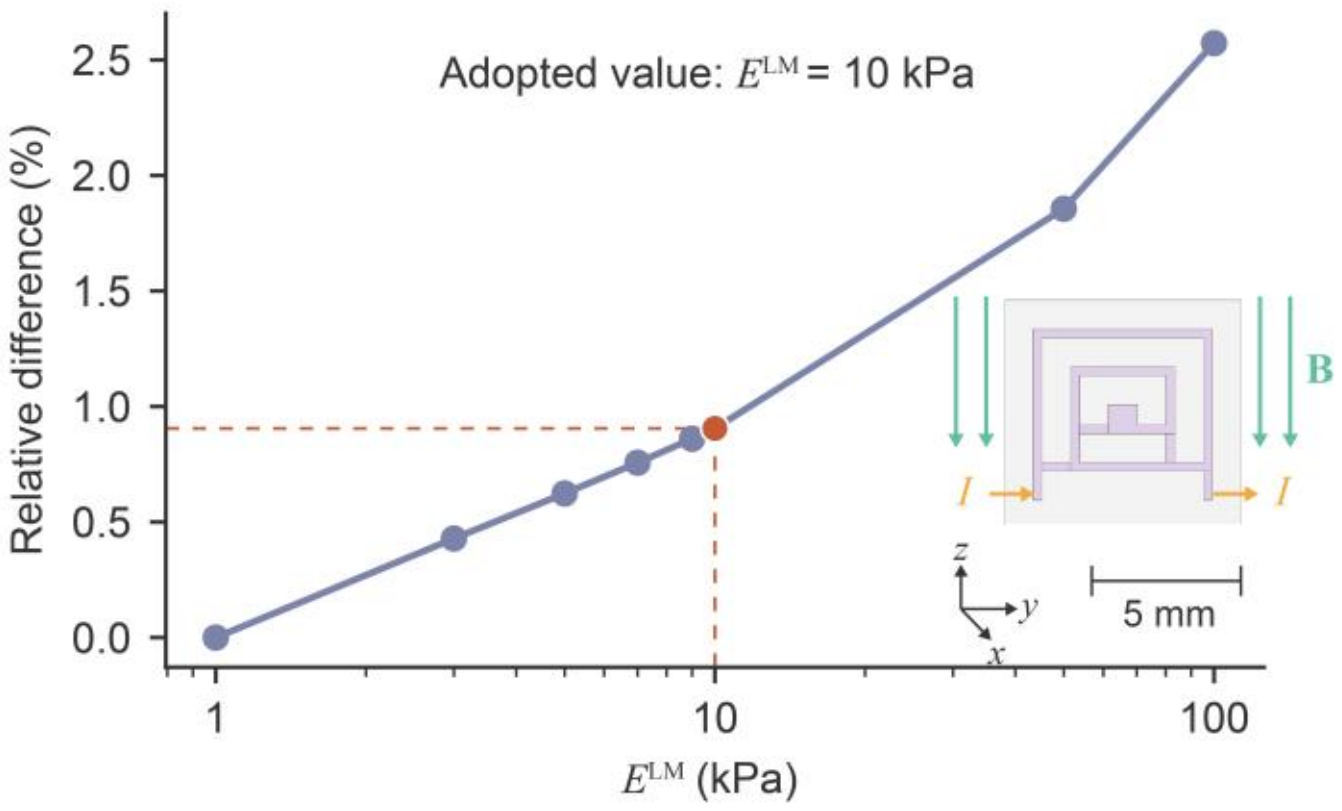

**Fig. 9. Sensitivity of the bending angle of a SEMA to the Young’s modulus of the liquid metal in simulation.**

The relative difference in the bending angle with respect to the case of $E^{LM}$ = 1 kPa is plotted as a function of $E^{LM}$. The Young’s modulus of the liquid metal is set to $E^{LM}$ = 10 kPa in the subsequent simulations. The inset shows the geometry of the simplified actuator model.